\documentclass[fleqn,usenatbib]{mnras}

\usepackage{newtxtext,newtxmath}

\usepackage[T1]{fontenc}
\DeclareRobustCommand{\VAN}[3]{#2}
\let\VANthebibliography\thebibliography
\def\thebibliography{\DeclareRobustCommand{\VAN}[3]{##3}\VANthebibliography}

\usepackage{graphicx}	
\usepackage{amsmath}	
\usepackage{physics}
\usepackage{hyperref}
\usepackage{multirow, tabularx}
\usepackage{array}
\usepackage[table, svgnames, dvipsnames]{xcolor}
\usepackage{makecell, cellspace, caption}
\usepackage{mathtools}
\usepackage{bm}         
\usepackage{url}
\usepackage{braket}
\usepackage{threeparttable}
\usepackage{orcidlink}
\usepackage[normalem]{ulem} 
\usepackage{marginnote}

\usepackage{lineno}                     
\usepackage{zebra-goodies}              
\zebranewnote{question}{orange}
\zebranewnote{revised}{red}

\makeatletter
\AddToHook{cmd/@mn@margintest/after}{%
  \if@twocolumn
    \ifx\@mn@currxpos\relax\else
      \ifx\@mn@currxpos\@empty\else
        \@tempdima=\oddsidemargin
        \if@twoside 
          \ifodd\@mn@currpage\relax\else
            \@tempdima=\evensidemargin
          \fi
        \fi
        \ifdim\@mn@currxpos<\dimexpr 1in+\@tempdima+\columnwidth+.5\columnsep\relax
          \@tempswafalse
        \else
          \@tempswatrue
        \fi
      \fi
    \fi
  \fi
}
\makeatother

\ExplSyntaxOn
\newcommand{\rev}[2]{%
  \textcolor{red}{#2}%
  \begingroup
  \setlength{\marginparwidth}{2.5pc}%
  \marginnote{\scriptsize\textcolor{red}{[\clist_use:nn {#1} {,\space}]}}%
  \endgroup
}
\newcommand{\revt}[2]{%
  \textcolor{red}{#2\space{\scriptsize[\clist_use:nn {#1} {,\space}]}}%
}
\ExplSyntaxOff

\makeatletter
\DeclareRobustCommand{\revstrike}[1]{%
  \begingroup
    \let\revstrike@citetp\NAT@@citetp
    \addto@hook\UL@hook{%
      \def\NAT@@citetp{\UL@hrest\revstrike@citetp}%
    }%
    \sout{#1}%
  \endgroup
}
\makeatother

\newcommand\Kelvin{\,{\rm K}}
\newcommand\Mpc{\,{\rm Mpc}}

\newcommand\pKpc{\, {\rm {pkpc}}}

\newcommand\Gyr{\,{\rm Gyr}}

\newcommand\kms{\,{\rm {km\, s^{-1}}}}
\newcommand\Msun{\,{\rm M_\odot}}

\newcommand\msunperyr{\, {\rm M_\odot}{\rm yr}^{-1}}

\newcommand\Msunperpcsq{\,{\rm M_\odot}{\rm pc}^{-2}}

\newcommand\figem{\bf}                  

\newcommand\softwarestyle{\sc}
\newcommand\simname{}
\newcommand\texteem{\bf\em}             
\newcommand\extword{\it}

\title[BCGs in COLIBRE]{Brightest Cluster Galaxies in the COLIBRE Simulation: A Three-Stage Assembly History}

\author[Qinglin Ma et al.]{
    Qinglin Ma\orcidlink{0009-0000-5148-9457}$^{1,2}$\thanks{E-mail: maqlin2023@gmail.com},
    Yangyao Chen\orcidlink{0000-0002-4597-5798} $^{3,4}$\thanks{E-mail: yangyaochen.astro@foxmail.com},
    Houjun Mo\orcidlink{0000-0001-5356-2419}$^{5}$,     
    Joop Schaye\orcidlink{0000-0002-0668-5560}$^{1}$,   
    Alejandro Ben\'itez-Llambay$^{6}$,\newauthor
    ~Evgenii Chaikin$^{1,7}$,
    Filip Hu\v{s}ko$^{1}$,
    Matthieu Schaller$^{1,8}$ and
    Alexander J. Richings$^{9,10}$
\\
$^{1}$Leiden Observatory, Leiden University, PO Box 9513, 2300 RA Leiden, the Netherlands\\
$^{2}$Department of Astronomy, Tsinghua University, Beijing 100084, China\\
$^{3}$School of Astronomy and Space Science, Nanjing University, Nanjing, Jiangsu 210093, China\\
$^{4}$Key Laboratory of Modern Astronomy and Astrophysics, Nanjing University, Ministry of Education, Nanjing, Jiangsu 210093, China\\
$^{5}$Department of Astronomy, University of Massachusetts, Amherst, MA 01003, USA\\
$^{6}$Dipartimento di Fisica G. Occhialini, Universit\`a degli Studi di Milano Bicocca, Piazza della Scienza 3, I-20126 Milano, Italy\\
$^{7}$Institute for Computational Cosmology, Department of Physics, University of Durham, South Road, Durham, DH1 3LE, UK\\
$^{8}$Lorentz Institute for Theoretical Physics, Leiden University, PO Box 9506, 2300 RA Leiden, the Netherlands\\
$^{9}$Centre for Data Science, Artificial Intelligence and Modelling, University of Hull, Cottingham Road, Hull, HU6 7RX, UK\\
$^{10}$E.~A. Milne Centre for Astrophysics, University of Hull, Cottingham Road, Hull, HU6 7RX, UK
}

\date{Accepted XXX. Received YYY; in original form ZZZ}

\pubyear{\the\year{}}

\begin{document}
\label{firstpage}
\pagerange{\pageref{firstpage}--\pageref{lastpage}}
\maketitle

\begin{abstract}
Brightest cluster galaxies (BCGs) are the most massive galaxies in the Universe, 
yet their assembly and the physical processes driving their 
evolution remain inadequately understood. Using the state-of-the-art
cosmological hydrodynamical simulation, {\softwarestyle Colibre}, we trace 
the assembly of 42 BCGs with stellar masses $>5\times10^{11}\Msun$ within
$50\pKpc$ at $z=0$ in a volume of $(200\,{\rm cMpc})^3$.
We find that the assembly of BCGs exhibits three distinct stages in 
terms of the spatial extent of the stellar distribution within their progenitor
host dark matter haloes: a stage at $z\gtrsim6$ where star formation is scattered 
within the host haloes, a stage at $2\lesssim z\lesssim6$ where star formation 
becomes centrally concentrated, and a stage at $z\lesssim2$ where accretion 
of {\extword ex situ} stars extends the spatial distribution of stars. 
Other properties of BCGs, in particular their stellar kinematics,
also vary systematically across the three stages.
We find that the stellar dynamics of BCGs
remain dynamically hot throughout their history,
and that they reach their coldest state, resembling a thick disc, 
at $z \approx 4$ when they grow to
$M_\star \approx 10^{10.5}\Msun$ and star formation becomes most
centrally concentrated. {\extword In situ} stars of BCGs at $z\gtrsim 3$ 
form with predominantly hot kinematics, while {\extword ex situ} stars
dominate both the mass budget and the contribution to the hot dynamics 
at later times after BCGs are quenched. These results are qualitatively consistent 
across the resolutions and active galactic nucleus (AGN) feedback models.
The pattern of assembly history found in this study has important implications 
for the archaeology of BCGs and can be tested by current and future observations.

\end{abstract}

\begin{keywords}
galaxies: kinematics and dynamics -- 
galaxies: formation -- 
galaxies: evolution --
galaxies: haloes -- 
galaxies: high-redshift --
galaxies: elliptical and lenticular, cD
\end{keywords}









\section{Introduction} 
\label{sec:introduction} 

Brightest cluster galaxies (BCGs) are the most luminous population of galaxies
in the Universe. In the $\Lambda$CDM paradigm of structure formation
\citep[e.g.][]{moGalaxyFormationEvolution2010},
BCGs reside in the densest volumes of the cosmic web and are co-assembled
with the most massive dark matter haloes \citep[e.g.][]{DeLuciabrightestclustergalaxies2007,KravtsovFormationgalaxyclusters2012,wangFindingProtoclustersTrace2021,wangCharacterizingAssemblyDark2024}.
The formation and evolution of BCGs thus probe the most extreme environments
in the Universe and the richest set of processes shaping galaxies, 
making them a unique laboratory for testing the physics of
galaxy formation and cosmology.

Observations over decades have accumulated a wealth of information on the 
properties of BCGs, which, with theoretical efforts using different
modelling techniques \citep[e.g.][]{wechslerConnectionGalaxiesTheir2018}, 
has been translated into a coherent understanding of their formation. 
The observed high luminosity and stellar mass of BCGs are directly 
interpreted as a consequence of their massive host haloes, according
to the empirically established stellar mass-halo mass relation 
\citep[e.g.][]{yangConstrainingGalaxyFormation2003,
yangEvolutionGalaxyDarkMatter2012,behrooziAVERAGESTARFORMATION2013}.
Similarly, the observed large sizes of BCGs are also expected from 
the large spatial extents of their host haloes 
\citep[e.g.][]{kravtsovSizeVirialRadiusRelation2013,somervilleRelationshipGalaxyDark2018,chenTwophaseModelGalaxy2024}.

Many BCGs are found to have not only an inner stellar distribution resembling that of
classical elliptical galaxies, but also an extended stellar envelope that often 
mixes with intra-cluster light (ICL) and shows no obvious truncation at 
large radii \citep[e.g.][]{Schombertbrightestclustermembers1988,GonzalezIntraclusterlightnearbygalaxy2005,klugeStructureBrightestCluster2020,Montesfaintlightgroupsclusters2022}.
This indicates a bimodal origin of the stellar components in BCGs, 
with the most appealing interpretation 
being that the inner and extended stellar components are formed via {\extword in situ}, 
dissipative star formation and {\extword ex situ}, dissipationless accretion, 
respectively \citep{NaabMinorMergersMassive2009,oserTwoPhasesGalaxy2010,ClauwensThreePhasesGalaxy2018,CookeStellarMassGrowthBrightest2019,wangRuffledFeathersMergerdriven2026}. 
All BCGs have a rich and massive globular cluster (GC) system whose 
members exhibit clear bimodality in color and metallicity \citep[e.g.][]{harrisPhotometricSurveyGlobular2023}, a consequence expected from 
the two channels that lead to the formation of GCs and the central limit theorem 
on the hierarchical assembly of BCGs \citep{ForbesExtendingGlobularClusterSystemHalo2018}.

BCGs host over-massive central supermassive black holes (SMBHs) compared to
galaxies with lower mass or later type \citep[e.g.][]{greeneIntermediateMassBlackHoles2020,
grahamAppreciatingMergersUnderstanding2023}, suggesting that multiple
growth channels take place in turn to seed and grow SMBHs
throughout the histories of BCGs \citep[e.g.][]{volonteriAssemblyMergingHistory2003,Volonteriformationsupermassiveblackholes2010,chenTwophaseModelGalaxy2026};
\citet{Cappellaribalckrelation_stellarmass2026}, however, find that these SMBHs
are only overmassive with respect to the $M_{\rm BH}$--$\sigma$ relation,
but not with respect to the relation with stellar mass.
The high masses of SMBHs also imply effective AGN feedback, which
heats the gas in the ecosystems of BCGs and quenches star formation
\citep[e.g.][]{weinbergerSupermassiveBlackHoles2018,liPhysicalProcessesCoevolution2025,whitakerQuenchingStarFormation2026,GottschewskiquenchBCG_TNGcluster2026}.

Despite the advances in understanding the formation of BCGs, several 
fundamental questions remain unresolved.
The early-type morphology of BCGs, an indication of their hot stellar 
dynamics, is historically interpreted as a consequence of mergers
that `heat' the stars born originally in cold discs \citep[e.g.][]{ToomreGalacticbridgestails1972,KazantzidisColdDarkMatterSubstructure2009}.
While mergers are indeed expected to be frequent in massive haloes and their 
dynamical impact is certainly important \citep[e.g.][]{VillalobosSimulationsminormergers2008,ScannapiecoFormationdiscs2009,hopkinsMergersBulgeFormation2010}, a competing scenario
in which stars can acquire their dynamical hotness at birth has been proposed
more recently 
\citep[e.g.][]{ceverinoHighredshiftClumpyDiscs2010,dekelEfficientFormationMassive2023,
yuBornThisWay2023,moTwophaseModelGalaxy2024}.
This poses the question of whether BCGs went through stages of cold dynamics that
were later erased by mergers, or whether they were born dynamically hot throughout 
their histories.
Related questions include how the central SMBHs of BCGs grow to their present-day masses, 
as both scenarios predict ways to feed the SMBHs
\citep[e.g.][]{fabianObservationalEvidenceActive2012,kormendyCoevolutionNotSupermassive2013,
heckmanCoevolutionGalaxiesSupermassive2014}; when and how the feedback from these SMBHs, 
together with other sources of quenching, drives the BCGs to be quiescent; whether
the dynamical transformation of BCGs is synchronized with the quenching 
of star formation, or the two are independent processes; and whether the formation of 
BCGs is a special case of galaxy formation, or whether a simple scaling up of the 
assembly histories of less massive galaxies reproduces those of BCGs.

One way to tackle these questions is to seek out the progenitors of BCGs at 
high redshift ($z$) through observations and link these progenitors at different 
$z$ to the present-day BCGs to form a continuous evolutionary sequence
\citep{ClauwensBCGtracks2017,wangFindingProtoclustersTrace2021,wangRelatingGalaxiesDifferent2023}.
Recent observational studies using, e.g., JWST and ALMA indeed provide such 
a glimpse into the early stage of BCG formation: massive, quasar-host 
galaxies are observed up to $z \approx 6$ \citep[e.g.][]{fanQuasarsIntergalacticMedium2023}, and star-formation 
and BH-growth histories are inferred for these objects; 
giant, disc-like galaxies are occasionally seen at intermediate $z$
\citep[e.g.][]{Wanggiantdiskgalaxy2025}, providing direct evidence for the existence of 
a massive disc phase and a potential pathway to form the present-day BCGs; 
high-resolution gas kinematics reveal an increasingly turbulent interstellar medium (ISM) towards
the early Universe, while simultaneously identifying rotational structures
in many high-$z$ galaxies \citep[e.g.][]{SmitRenskeCIIgighzdisk2018,FersterSchreiberStarFormingGalaxies2020,Rizzostronglenhighzdisk2020,NeelemanALMAhighzdisk2020,rowlandREBELS25DiscoveryDynamically2024,RowlandREBELS25MultiphaseMorphology2026};
the distribution of morphological properties of high-$z$ galaxies 
appears statistically consistent with prolate spheroids 
\citep{wangKinematicNatureApparent2024}. Interpreting these observations, 
however, requires dealing with the caveats introduced by, for example, sample 
selection \citep{DanhaivedawnDisks2025}, property measurements
\citep{wangJWSTMIRIReveals2025}, and the diversity in the assembly of massive
haloes that breaks the mass ordering and prevents the link of galaxies
across different $z$ from being established \citep{ClauwensBCGsprogenitor2016,chenMassiveDarkMatter2023}.

In this paper, we adopt a complementary approach to study the formation of 
BCGs by using a state-of-the-art cosmological hydrodynamical simulation from 
the COLd Ism and Better REsolution ({\softwarestyle Colibre}) project 
\citep{SchayeCOLIBRE2026,ChaikinsmfsfrCOLIBRE2026}. 
{\softwarestyle Colibre} is designed to model the formation and evolution of 
galaxies in a cosmological context, with physical and numerical treatments 
significantly improved compared to previous simulations, 
and is found to reproduce a wide range of observed properties   
of galaxies
\citep[e.g.][]{
LagosKSlawCOLIBRE2025,SchayeCOLIBRE2026,ChaikinsmfsfrCOLIBRE2026,LudlowsizeCOLIBRE2026,LuGalaxyLuminosityFunctionsz02026,Shardagasmetallicityrelation2026}. 
Among the features of {\softwarestyle Colibre}, of particular relevance to this 
study are the remarkable numerical convergence in galaxy morphology
\citep{LudlowsizeCOLIBRE2026,ForouharMorphologiesPresentday2Colibre2026}, 
the improved ability to resolve the cold ISM \citep{HuppenkothenatomicISM2026}, and the super-sampled 
dark matter particles that reduce artificial heating of the stellar component \citep{Ludlowheatingstellarmotions2021,LudlowSpuriousHeatingStellar2023,SchayeCOLIBRE2026},
all expected to be important for galactic dynamics in the early Universe
when the potential of haloes is highly dynamical 
\citep[e.g.][]{zhaoGrowthStructureDark2003,moTwophaseModelGalaxy2024}
and the ISM of galaxies is highly turbulent
\citep[e.g.][]{maSimulatingGalaxiesReionization2018,parlantiALMAHintsPresence2023,rowlandREBELS25DiscoveryDynamically2024}.
These allow us to study the formation of BCGs in a way closer to first 
principles, making every resolution element traceable across cosmic time, 
and the origin and fate of each component in a BCG identifiable.
We focus particularly on the dynamics of BCGs and their progenitors in this paper.
While the growth of SMBHs and their role in driving the
transition between the stages are discussed, a detailed modelling of SMBH
growth and feedback is deferred to future studies.
Our purpose is not to fully answer the aforementioned questions about
BCG formation, but to provide a self-consistent view within the
parameter space allowed by the current structure-formation paradigm.

This paper is organized as follows. In \S\ref{sec:dataandmethods}, we introduce
the simulation and the sample and properties of BCGs. In \S\ref{sec:result}, 
we show the main results, with a `three-stage' pattern of assembly history 
of BCGs highlighted and processes driving the pattern discussed. 
In \S\ref{sec:summary-and-discussion}, we summarize our results and discuss
their implications.

\section{The data}
\label{sec:dataandmethods}
\subsection{The COLIBRE simulations}
\label{ssec:simulation}

The simulation used in this paper is part of the 
{\softwarestyle Colibre} project \citep{SchayeCOLIBRE2026}, 
a new suite of cosmological simulations of galaxy formation using smoothed 
particle hydrodynamics (SPH). As the successor of the {\softwarestyle Owls} \citep{schayestarforming2010} and the {\softwarestyle Eagle} projects \citep{schayeEAGLEProjectSimulating2015}, 
{\softwarestyle Colibre} implements a set of new or updated subgrid physics, such as 
a cooling model that extends down to $10\Kelvin$, with a hybrid chemistry network 
that evolves hydrogen and helium species out of equilibrium while metal cooling 
uses equilibrium tables corrected for the non-equilibrium abundance of free 
electrons from hydrogen and helium \citep{PloeckingerHYBRIDCHIMES2025};
the on-the-fly tracking of dust creation, growth and destruction, and their 
effects on cooling, heating and chemistry \citep{TrayfordDust2026}; 
a gravitational instability-based star formation criterion, taking both thermal 
and turbulent velocity dispersions 
into account \citep{NobelsSubgridModels2024}; 
and multiple channels of pre-supernova (SN) stellar feedback
\citep{BenitezLlambayCOLIBRE2026}.
The subgrid prescription further includes a chemical enrichment module that 
accounts for the turbulent diffusion of metals \citep{CorreaSubgridEnrichment2026}, 
new implementations of supernova feedback \citep{ChaikinThermalKineticSN2023,SchayeCOLIBRE2026}, and new models for black hole accretion and AGN feedback 
\citep{baheCOLIBRE2022,SchayeCOLIBRE2026,huskoHybridActiveGalactic2026}.
{\softwarestyle Colibre} also improves the numerics by e.g. $4\times$ super-sampling 
for the dark matter;
adopting a new simulation code, {\softwarestyle Swift} \citep{SchallerSWIFT2024};
and using a new subhalo finder, {\softwarestyle Hbt-herons} \citep{ForouharMorenoSubhalofinder2025}, 
specially tailored from {\softwarestyle Hbt+} \citep{HanHBT2020} for hydrodynamical simulations.
Initial conditions (ICs) for the simulations are constructed with 
{\softwarestyle Monofonic} \citep{Hahninitialconditions2021,Michauxinitialconditions2021}. 
The cosmology used is a flat $\Lambda$CDM cosmology 
with parameters given by $\Omega_{\rm m} = 0.306$, 
$\Omega_{\rm b} = 0.0486$, $\Omega_\Lambda = 0.693922$, 
and $H_{\rm 0} = 68.1\kms\Mpc^{-1}$ \citep{DESY1results2022}.
For a detailed description of the model and the simulation suite, 
we refer readers to \citet{SchayeCOLIBRE2026}.

In this work, we use {\simname L200m6}, the run with the highest resolution among 
those with a volume of $(200\,{\rm cMpc})^3$ (see \S\ref{ssec:sample} for the justification).
This run has a mass resolution of $2.42\times10^6\,\Msun$ for dark matter particles 
and an initial mass of $1.84\times10^{6}\,\Msun$ for gas particles; the gravitational 
softening length for all particle types is $\epsilon_{\rm soft} = 1.8\,{\rm ckpc}$ 
at $z \geqslant 1.57$ and $\epsilon_{\rm soft} = 0.7\pKpc$ otherwise.
The calibration \citep{ChiakinCOLIBRE2026} of the subgrid model 
in {\softwarestyle Colibre} is performed using the observed galaxy stellar mass 
function and size-mass relation at $z \approx 0$ in the range of stellar masses 
$10^{9}$--$10^{11.3}\Msun$,
lower than those of BCGs studied in this paper. Thus, our results for BCGs may be considered a prediction that can be tested using observations.

The catalogues of haloes, subhaloes, galaxies and subhalo merger trees
are constructed from the output snapshots of particles, following the
procedures described by \citet{ForouharMorenoSubhalofinder2025}
and \citet{McGibbonSOAP2025}.
In brief, haloes are identified as friends-of-friends (FoF) groups
by linking dark matter particles with a scaled linking length of 0.2
\citep{davisEvolutionLargescaleStructure1985}, to which baryonic
particles (gas, stars, and black holes) are linked.
FoF haloes with more than 32 particles (in all species) are decomposed into
self-bound subhaloes using {\softwarestyle Hbt-herons}
\citep{ForouharMorenoSubhalofinder2025}, a hierarchical bound-tracing
subhalo finder that also provides the merger trees of subhaloes.
Subhaloes with at least 20 bound particles are retained, among which
the one with the lowest specific orbital kinetic energy relative to the
centre of mass of its FoF halo is selected as the central subhalo,
and the remaining subhaloes in the halo are classified as satellites.

The main progenitor of a subhalo is defined as the subhalo in the previous
snapshot that shares the majority 
of its most bound tracer particles used in {\softwarestyle Hbt-herons},
and the chain of main progenitors across snapshots defines the main
branch of the subhalo.
Other properties of a subhalo, such as the masses in different particle
types and in total within different apertures, are computed using
Spherical Overdensity Aperture Processor ({\softwarestyle Soap}; \citealt{McGibbonSOAP2025}) and provided in the catalogues.
The virial radius ($R_{\rm halo}$) of a halo is the radius within which the
mean mass density equals that predicted by the spherical collapse model
\citep{bryanStatisticalPropertiesXRay1998} at the redshift when the halo
is identified, and the virial mass ($M_{\rm halo}$) of the halo
is the total mass enclosed within $R_{\rm halo}$.
The virial velocity and dynamical timescale of a halo are defined as
$V_{\rm halo} = \sqrt{GM_{\rm halo}/R_{\rm halo}}$ and
$t_{\rm dyn} = R_{\rm halo}/V_{\rm halo}$, respectively.


\subsection{The sample of brightest cluster galaxies} 
\label{ssec:sample} 

We define our sample of BCGs as central galaxies with stellar mass
$M_{\rm \star, 50\pKpc}>5\times 10^{11}\Msun$ at $z = 0$.
Here, the stellar mass is provided by {\softwarestyle Soap} as the sum of the
masses of stellar particles bound to the subhalo and lying in a 3D spherical 
aperture with a radius of $50\pKpc$ from the subhalo centre,
and the subhalo centre is defined as the position of the most-bound 
particle in the subhalo.
This definition of BCG mimics the observational selection of the 
brightest galaxy in a cluster, and the specific aperture used here 
is found to provide a mass estimate close to those obtained from 
observations \citep{SchayeCOLIBRE2026,LudlowsizeCOLIBRE2026}. Note that 
galaxy properties defined in \S\ref{ssec:properties} and analyzed 
throughout this paper adopt apertures different from the one used 
here for sample selection.
Galaxies at this mass scale are found to exhibit an upturn in the stellar 
size-mass relation \citep[e.g.][]{shenSizeDistributionGalaxies2003,vanderwel3DHST+CANDELSEvolutionGalaxy2014,bernardiSystematicEffectsSizeluminosity2014}, 
often interpreted as a consequence of accretion of 
{\extword ex situ} stars
\citep[e.g.][]{NaabMinorMergersMassive2009,chenTwophaseModelGalaxy2024}. 
Our sample therefore represents a unique population of galaxies, 
as the stage in which {\extword ex situ} stars dominate the
stellar-mass budget may be missing in less massive galaxies.

Galaxies with such high stellar masses are rare, with a number
density of $\approx 10^{-5}\,{\rm cMpc}^{-3}$ at $z = 0$
\citep[e.g.][]{liDistributionStellarMass2009,hePhotometricPropertiesLuminosity2013,
chenELUCIDVICosmic2019,xuPhotometricObjectsCosmic2022a}.
To obtain a robust sample of a few tens of BCGs
with minimal Poisson noise,
a volume of $\gtrsim 10^6\,{\rm cMpc}^3$ is required.
We thus focus on the {\simname L200m6} run, which simulates a cubic volume
of $200 \, {\rm cMpc}$ on a side at the highest resolution available for that volume.
A BCG at $z = 0$ is thus sampled with $\gtrsim 2\times10^5$ stellar particles
with $\epsilon_{\rm soft}$ much smaller than the $\approx 100\pKpc$ extent of
the stellar component (see below), ensuring that the internal structure and assembly
of the galaxy are properly resolved at present.
The large volume of the {\simname L200m6} run also ensures that 
cosmic variance is small for our sample
\citep{mosterCOSMICVARIANCECOOKBOOK2011,chenELUCIDVICosmic2019,chenMassiveDarkMatter2023}.
The final sample contains 42 BCGs at $z = 0$, which will be examined
throughout this paper. Their stellar masses span 
$M_{\rm \star, 50\pKpc} = 5\times10^{11}$--$1.15\times10^{12}\,\Msun$, 
with a median of $6.2\times10^{11}\Msun$, and their halo masses span 
$M_{\rm halo} = 6.7\times10^{13}$--$1.4\times10^{15}\Msun$, with a median of 
$2.4\times10^{14}\,\Msun$.

\begin{figure*} \centering
    \includegraphics[width=0.92\textwidth]{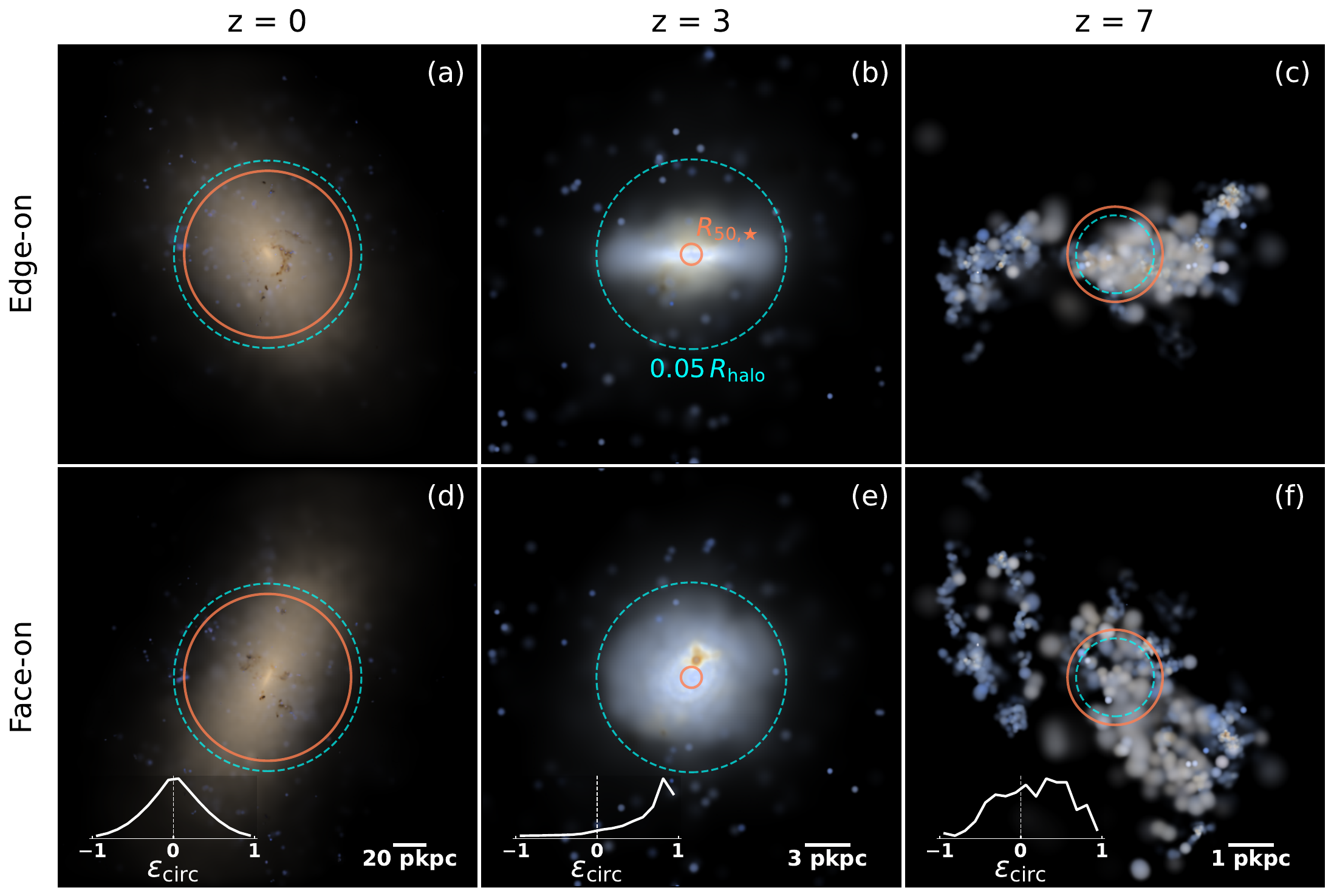}
    \caption{
    \textbf{HST-like images of a representative BCG.}
    Here we show the synthetic images viewed edge-on (top row) and face-on (bottom row) at three 
    redshifts (different columns). 
    The {\softwarestyle Track} ID of this BCG at $z=0$ is 69491, and its stellar 
    masses within $2R_{50,\star}$ at $z=0$, $3$ and $7$ are $\approx 6.3\times10^{11}\Msun$, 
    $\approx 5.4\times10^{10}\Msun$ and $\approx 3.2\times10^{8}\Msun$, respectively. 
    Each image is obtained by projecting bound stellar particles within a cubic 
    region centred on the most bound particle of the BCG, with side lengths of 
    $280$, $30$, and $10\pKpc$ for the three redshifts, respectively.
    The orange and cyan circles mark $R_{50,\star}$ and
    $0.05 R_{\rm halo}$, respectively, from the subhalo centre.
    In each edge-on map (top row), the disc normal direction of the stellar 
    component (see \S\ref{ssec:properties} for definition) is aligned with the 
    vertical axis of the image; in each face-on map (bottom row), the angular 
    momentum direction points along the line of sight.
    The inset panel in each face-on map shows the mass-weighted 
    distribution of circularity ($\epsilon_{\rm circ}$) of stars within $2R_{50,\star}$.
    }
    \label{fig:Image}
\end{figure*}

\begin{figure*} \centering
    \includegraphics[width=1\textwidth]{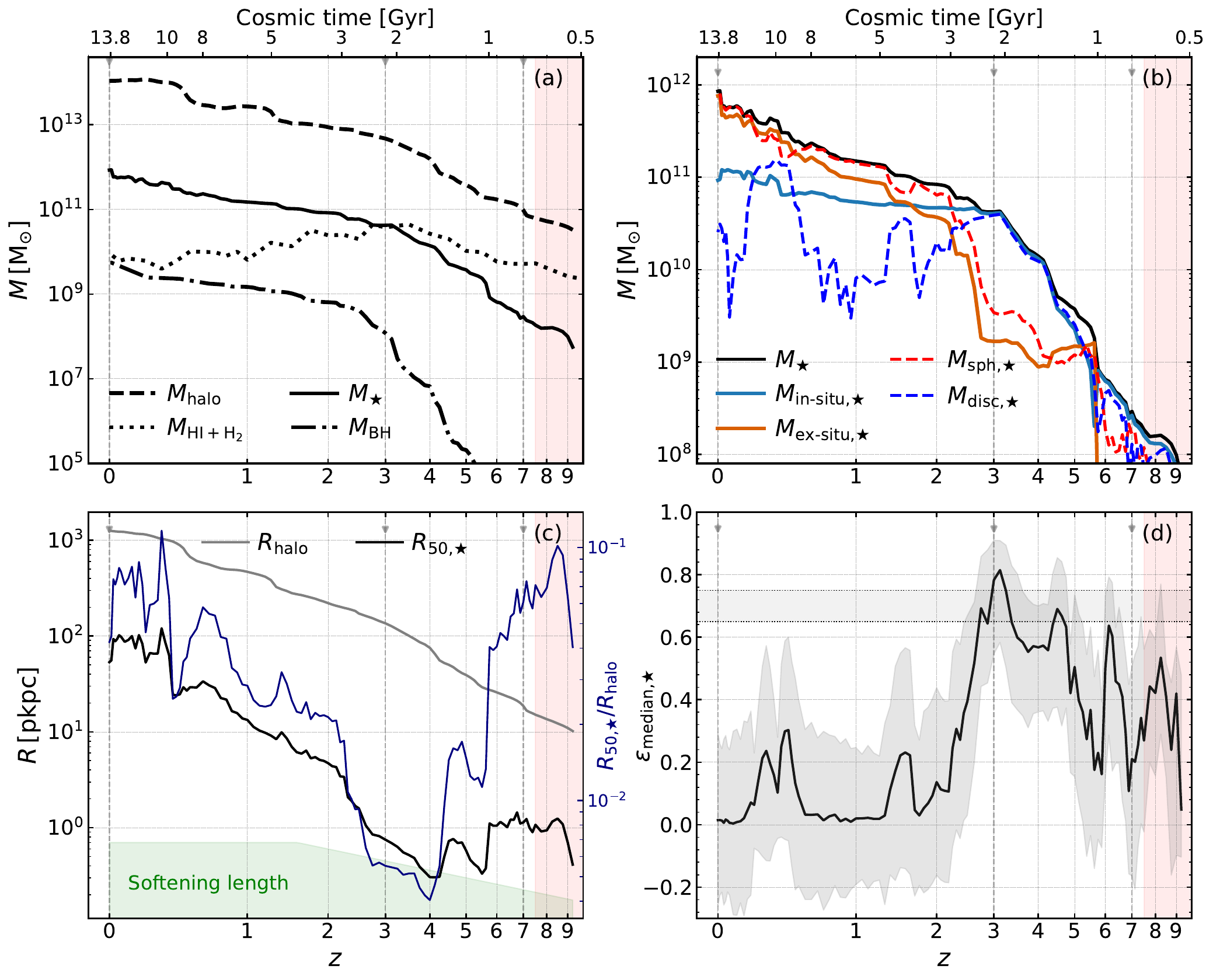}
    \caption{
    \textbf{Properties as functions of redshift along the main progenitor branch 
    of a representative BCG.}
    The BCG shown here is the same as that shown in Fig.~\ref{fig:Image},
    and the three redshifts displayed in Fig.~\ref{fig:Image} are 
    marked here by the grey vertical lines with arrows in each panel.
    {\figem (a)}, masses of halo ($M_{\rm halo}$), 
    neutral gas (in the form of atomic and molecular 
    hydrogen, $M_{\rm HI+H_2}$), 
    stars ($M_{\star}$), and central black hole ($M_{\rm BH}$). 
    {\figem (b)}, decomposition of $M_\star$ into {\extword in situ} and
    {\extword ex situ} components ($M_{\text{in-situ},\,\star}$ and
    $M_{\text{ex-situ},\,\star}$), and  into spheroid and disc components 
    ($M_{\text{sph},\,\star}$ and $M_{\text{disc},\,\star}$).
    {\figem (c)}, virial radius of the halo ($R_{\rm halo}$),
    stellar half-mass radius of the galaxy ($R_{50,\star}$),
    and their ratio ($R_{50,\star}/R_{\rm halo}$, right axis). 
    {\figem (d)}, median stellar circularity 
    ($\epsilon_{\rm median,\star}$) of the galaxy (black curve).
    In each panel, the red shaded band 
    indicates the redshift range in which the galaxy contains fewer than 
    $100$ stellar particles.  
    The green band in {\figem (c)} indicates the scales below 
    the gravitational softening length.
    The grey shaded region around the black curve in {\figem (d)}
    shows the $16^{\rm th}$--$84^{\rm th}$ percentiles of 
    $\epsilon_{\rm circ}$ of the stellar particles in this BCG, and the
    grey horizontal band indicates a range of            
    $\epsilon_{\rm median,\star} \in [0.65,0.75]$ that is commonly used to separate a dynamically 
    cold disc from hotter components. 
    The stellar, gas and black hole properties are computed using only bound particles.
    See \S\ref{ssec:properties} for the definitions of the displayed 
    quantities.
    This figure shows that the BCG undergoes three distinct stages
    in its assembly history. See \S\ref{sec:result} for details.
    }
    \label{fig:Image_evolution}
\end{figure*}

\subsection{Properties of individual galaxies}
\label{ssec:properties}

To obtain the assembly history of a BCG, we evaluate the properties of its main 
progenitor at each snapshot.
While our sample of BCGs contains only central galaxies at $z=0$, their
progenitors might have been satellites at earlier times due to
backsplash events \citep[e.g.][]{wangDissectTwohaloGalactic2023}. 
To make the interpretation cleaner, snapshots in which the progenitor is a 
satellite are excluded from the analysis, so that effects of ongoing 
environmental processes are mitigated. We note, however, that this
does not mean the environmental effects are completely erased, as 
such effects may work on larger scales 
\citep[e.g.][]{kauffmannReexaminationGalacticConformity2013,wangDissectTwohaloGalactic2023} 
or leave long-lasting imprints on properties of halo and galaxy 
\citep[e.g.][]{chenRelatingStructureDark2020,
zhangUnexpectedClusteringPattern2025}.
This excludes only about $5\%$ of the snapshots for the entire sample ($2.5\%$ of
snapshots at $z<6$), and therefore our statistical results represent those for
the majority of the BCG assembly history.

To characterize the size of a galaxy, we use the stellar half-mass radius,
$R_{\rm 50,\star}$, defined as the radius from the subhalo centre that encloses 
$50\%$ of the total mass of bound stellar particles in the subhalo. 
Here we include all bound stellar particles, rather than only stars within 
a fixed aperture, for two reasons: (i) observations have revealed very 
extended stellar haloes around BCGs, and the boundary of a BCG in observations 
is itself ambiguous
\citep[e.g.][]{mowlaMassdependentSlopeGalaxy2019,
klugeStructureBrightestCluster2020,huangOuterStellarMass2022};
(ii) our purpose is not to mimic a specific definition in observation, 
which is often limited by, e.g. the depth of the survey,
but to define the spatial extents of BCGs in a physically
motivated way.
In Appendix~\ref{app:boundary}, we examine the impact of adopted apertures, 
where we find that our conclusions remain qualitatively robust.

The stellar mass ($M_\star$) of a galaxy is 
defined as the total mass of bound stellar particles within an aperture with 
a radius of $2R_{\rm 50,\star}$ from the galaxy centre;
the neutral gas mass ($M_{\rm HI+H_2}$) of the galaxy is defined as the 
total mass of atomic and molecular hydrogen in the bound gas particles, 
and the black hole mass ($M_{\rm BH}$) of a galaxy
is defined as the mass of the most massive one among the bound black hole 
particles, both accounting only for the particles   
within the same aperture as that for $M_\star$.
This aperture is chosen to include the main body of a galaxy \citep{ForouharMorphologiesPresentday2Colibre2026} while
excluding the extended stellar envelope, 
which cannot be reliably identified by the adopted 
subhalo-finding algorithm due to the ambiguity in assigning these
weakly bound particles to the subhaloes or the intra-cluster stellar 
component.
The chosen aperture also
facilitates comparisons with results in the literature that use similar definitions
\citep[e.g.][]{pillepichFirstResultsIllustrisTNG2018}. 
For one of our BCGs at $z \lesssim 1$, the measured $M_{\rm BH}$ 
exhibits sudden jumps caused by the repositioning of black holes
\footnote{Because dynamical friction remains unresolved for 
all but the most massive black holes, black holes are continuously moved 
down the gravitational potential gradient 
\citep[see][for a discussion]{baheCOLIBRE2022}.}
that may move the most massive black hole from the central galaxy 
to a satellite. We remove these snapshots with sudden jumps in 
$M_{\rm BH}$ from our analysis for the black hole mass.

As shown in \citet[see their fig.~6]{ForouharMorphologiesPresentday2Colibre2026},
galaxies represented by $\lesssim 100$ stellar particles are biased towards 
disky morphology and cold kinematics due to the sampling noise that artificially
reduces the spherical symmetry and yields non-zero angular momentum.
We thus exclude the under-sampled snapshots of BCG progenitors by restricting 
our analysis to those with more than 100 stellar particles within 
$2R_{50,\star}$.

We further classify each stellar particle according to its origin, 
so that the formation of stars in BCGs can be dissected 
(see \S\ref{ssec:disection}).
To describe the origin of a stellar particle $S$ that has assembled in a galaxy $G$
at a given redshift $z$, we trace the particle back in time to identify its
birth-time progenitor, $S_{\rm f}$, which has just formed as a stellar particle
out of a gas particle. The redshift of $S_{\rm f}$ is defined as the
formation redshift, $z_{\rm f}$, of $S$. We define $S$ as `{\extword in situ}'
if $S_{\rm f}$ is bound to the main-branch progenitor of $G$ at
$z_{\rm f}$; otherwise, it is classified as `{\extword ex situ}'.
For the galaxy $G$, we collect the set of stellar particles bound to $G$ within 
$2R_{\rm 50,\star}$ at the redshift $z$ in question, 
and we denote this set as $\{S\}$. 
The mass of {\extword in situ} stars among $\{S\}$ is denoted as
$M_{\text{in-situ},\star}$, while the mass of {\extword ex situ} stars is denoted
as $M_{\text{ex-situ},\star}$.

To quantify the dynamical state of a galaxy, we use the circularity parameter of each particle \citep{Abadicircularity2003}, defined as
\begin{equation}
    \epsilon_{\rm circ} = \frac{j_z}{j_{\rm c}(E)}
    \,,
    \label{eq.circularity}
\end{equation}
which describes the orbital configuration of the particle. Here, $j_z$ is the specific 
angular momentum of the particle along the normal direction of the galactic disc, 
and $j_{\rm c}(E)$ is the specific angular momentum expected for a circular orbit 
with the same binding energy $E$ as 
the particle in question. 
To define the normal direction of the disc while mitigating the irregularities 
introduced by, e.g. mergers or clumpy accretion, we adopt
an iterative approach. We first calculate the total angular momentum of all bound stellar particles
within $2R_{\rm 50,\star}$ and use the direction of this angular momentum 
as the initial normal direction. We then identify the stellar particles with 
$\epsilon_{\rm circ} \geq 0.25$ and use them to recalculate the total 
angular momentum to update the normal direction of the disc, as well as the 
$\epsilon_{\rm circ}$ of all particles.
This process of particle selection and angular momentum calculation
is repeated until the disc orientation changes by less than $10^{\circ}$ between 
successive iterations.

We define the following two quantities to describe the dynamical properties of a galaxy.
\begin{enumerate}
    \item $\epsilon_{\rm median,\star}$: 
    the median circularity of all bound stellar particles within $2R_{\rm 50,\star}$. 
    This is a quantity that indicates whether the stellar 
    system of a galaxy is dominated by ordered rotation or 
    random motion.
    Commonly used thresholds to separate thin-disc-dominated systems from 
    dynamically hotter ones (e.g. those dominated by a thick disc or spheroid)
    lie in the range $\epsilon_{\rm median,\star} \approx 0.65$
    --$0.75$ \citep[e.g.,][]{Abadicircularity2003,TrayfordStarFormationRateStellar2019,
    yuBurstyOriginMilky2021,zanaMorphologicalDecompositionTNG502022,duKinematicDecompositionIllustrisTNG2020}. 
    \item $f_{\rm sph,\star}$: 
    the spheroid-to-total ratio in stellar mass, 
    defined as $f_{\rm sph,\star} \equiv M_{\rm sph,\star}/M_\star$, where 
    $M_{\rm sph,\star}$ is the mass of the stellar spheroid, defined to be twice
    the mass of bound stellar particles in counter-rotation (i.e. $\epsilon_{\rm circ} \leq 0$)
    within $2R_{\rm 50,\star}$. So defined,
    $f_{\rm sph,\star} \approx 1$ indicates a stellar system dominated by 
    random motion, such as a stellar bulge or halo, while 
    $f_{\rm sph,\star} \approx 0$ indicates a stellar system dominated by 
    ordered rotation, such as a thin disc.
    As a complementary measure, the mass of the stellar disc is denoted as
    $M_{\rm disc,\star} \equiv M_\star - M_{\rm sph,\star}$,
    and the disc-to-total ratio in stellar mass is defined as 
    $f_{\rm disc,\star} \equiv M_{\rm disc,\star}/M_\star = 1 - f_{\rm sph,\star}$.
\end{enumerate}
As both $\epsilon_{\rm median,\star}$ and $f_{\rm sph,\star}$ are 
related to the relative importance of ordered (i.e. `cold') motion and random (i.e. `hot') 
motion in the stellar system of a galaxy, they are metrics of a general concept of 
`dynamical hotness' of the galaxy, with larger $f_{\rm sph,\star}$ or 
smaller $\epsilon_{\rm median,\star}$ indicating a hotter stellar system
(see e.g. \S2.1.2 of \citealt{MaTwoPhaseFormationGalaxies2026}
for an alternative metric).
We note that there are a few cases where $f_{\rm sph,\star}>1$, which 
are caused by a small fraction of counter-rotating stars with high $\left|j_z\right|$. These cases occur for both low-mass progenitors of BCGs and BCGs
at low $z$, but rarely during the intermediate redshifts.
Most of these stars have recently been accreted from merging satellites 
\citep[e.g.][]{Abadicircularity2003} or formed from accreted gas 
\citep[e.g.][]{AlgorryCounterrotatingStarsSimulated2014,
BevacquaIntegralfieldKinematicsStellar2022} 
in orbits misaligned with the stellar disc of the central galaxy, 
which causes the disc normal direction to flip. 
The exact direction of the post-merger disc depends on how the galaxy relaxes 
after the merger, and the disc normal during the merger is thus ambiguous. 
In these cases, we manually invert the normal direction
of the disc and recompute $f_{\rm sph,\star}$, ensuring $0 \leqslant f_{\rm sph,\star} \leqslant 1$ 
for all cases. Such a manual correction is applied only to about $2\%$
of the snapshots for the whole sample, and is thus not expected to significantly 
affect the statistics presented.

\section{The assembly of brightest cluster galaxies}
\label{sec:result}


Fig.~\ref{fig:Image} shows the synthetic images in edge-on (panels a--c) and 
face-on (panels d--f) views for an example BCG at $z=0$
and its main-branch progenitors at $z=3$ and $z=7$. Here,
the images are produced with {\softwarestyle Partridge}
(Hu\v{s}ko et al., in prep.), a synthetic-observation pipeline that generates
dust-obscured, rest-frame $gri$ images of the stellar light of galaxies in
{\softwarestyle Colibre}.
At each $z$, the mass-weighted distribution of $\epsilon_{\rm circ}$ of all bound stellar
particles within $2R_{\rm 50,\star}$ is shown in an inset. The formation 
history of this galaxy, as represented by the evolution of the properties 
defined above along the main progenitor branch, is shown in 
Fig.~\ref{fig:Image_evolution}.
At $z \lesssim 7.5$, the galaxy has assembled more than 100 bound stellar 
particles, which is the threshold we adopt in the subsequent figures
and discussions for the BCG progenitors.
We note that this example galaxy is representative of the remaining 41
BCGs in our sample: its evolutionary track closely follows the median evolution
of the sample, as shown in Fig.~\ref{fig:Three_stages_evolution}, where the
track of this galaxy is also overlaid for comparison.

A noteworthy feature of this galaxy is its size evolution,
as seen in Fig.~\ref{fig:Image_evolution}(c): $R_{50,\star}$
fluctuates around a constant
value of $\lesssim 1\pKpc$ during the first $2\Gyr$ ($z \gtrsim 3$),
and then expands at a rate faster than that of its dark matter halo, reaching
$\approx 100\pKpc$ at $z = 0$;
consequently, the galaxy-to-halo size ratio exhibits a V-shaped evolution, 
with a minimum of $R_{50,\star}/R_{\rm halo} = 0.005$ in the intermediate 
redshift range $z \approx 3$--$4$, and much larger values of 
$R_{50,\star}/R_{\rm halo} \approx 0.05$ at both higher and lower $z$. 
Such a large size ratio at low $z$ may be expected, given that BCGs
in the local Universe are known to have assembled extended 
stellar envelopes through a `dry' channel, in which stars accreted from 
merging satellites are unable to dissipate kinetic energy as 
efficiently as gas
\citep[e.g.][]{NaabMinorMergersMassive2009,
oserTwoPhasesGalaxy2010,oserCosmologicalSizeVelocity2012,ClauwensThreePhasesGalaxy2018,
klugeStructureBrightestCluster2020,huangOuterStellarMass2022,
euclidCollaborationEuclidQuickData2026}.
The large size ratio at high $z$, when the BCG has a stellar mass
comparable to that of dwarf galaxies in the local Universe,
is even higher than that of an ultra-diffuse galaxy (UDG) of similar mass at low $z$
\citep[e.g.][]{vandokkumFortysevenMilkyWaysized2015,
dicintioNIHAOXIFormation2017,
zhangUnexpectedClusteringPattern2025,
MaInterpretingstrongclustering2026}. 
We caution, however, that the BCG at high $z$ is far from being
dynamically settled, as indicated by its irregular morphology and 
clumpy stellar distribution (Fig.~\ref{fig:Image}c, f), and the reason 
for its large size ratio may thus differ from that of a UDG at low $z$,
as to be discussed in \S\ref{ssec:dissipation}.

Other properties shown in Fig.~\ref{fig:Image_evolution} also exhibit significant 
evolution. At $z = 7$, the galaxy is irregular and clumpy
(Fig.~\ref{fig:Image}c, f), with a centralized distribution of stellar 
$\epsilon_{\rm circ}$ (inset in Fig.~\ref{fig:Image}f) 
and a low $\epsilon_{\rm median,\star}$ (Fig.~\ref{fig:Image_evolution}d) indicating hot 
stellar dynamics. 
At $z = 3$, the galaxy appears more regular and disc-like
(Fig.~\ref{fig:Image}b, e), with the distribution of stellar $
\epsilon_{\rm circ}$ skewed toward positive values and $\epsilon_{\rm median,\star}$ 
reaching the maximum of $\approx 0.75$.
This places the galaxy at the boundary between the thin-disc and thick-disc regimes
(grey horizontal band in Fig.~\ref{fig:Image_evolution}d),
indicating that the condition for forming a dynamically cold disc
is about to be met.
However, the subsequent evolution reverses this trend, destroys the disc 
(Fig.~\ref{fig:Image_evolution}b) and reduces $\epsilon_{\rm median,\star}$ 
(Fig.~\ref{fig:Image_evolution}d).
At $z = 0$, the stellar distribution becomes smooth and the stellar dynamics 
are hot again.

The pattern of size evolution of this BCG example closely resembles the pattern found 
in \citet{MaTwoPhaseFormationGalaxies2026} for Milky Way (MW)-sized galaxies at $z=0$ in {\softwarestyle Fire-2} simulations: 
star formation is initially scattered in space, 
with a high ratio of $R_{50,\star}/R_{\rm halo}$,
and then becomes centrally concentrated in the very inner region of the host halo. 
An obvious difference is that the BCG has a third stage, in which the galaxy size
expands again. 
This, as already noted in \S\ref{ssec:sample},
marks BCGs as a unique population that undergoes an extra
evolutionary stage not shared by lower-mass galaxies. 
The three stages of morphology evolution of this BCG example and the mass scales 
at which the transitions between stages occur closely resemble 
those identified by \citet{ClauwensThreePhasesGalaxy2018} in the {\softwarestyle Eagle} simulation:
galaxies have spheroidal morphologies at $M_\star \lesssim 10^{9.5}\Msun$, 
become disky at higher $M_\star$, and then return to spheroidal 
morphologies at $M_\star \gtrsim 10^{10.5}\Msun$.
These features of morphology evolution, as will be discussed comprehensively in this
section, are driven by processes tightly related to the size evolution.

\subsection{The three stages of assembly}
\label{ssec:three-stage-evolution}

\begin{figure*} \centering
    \includegraphics[width=0.96\textwidth]{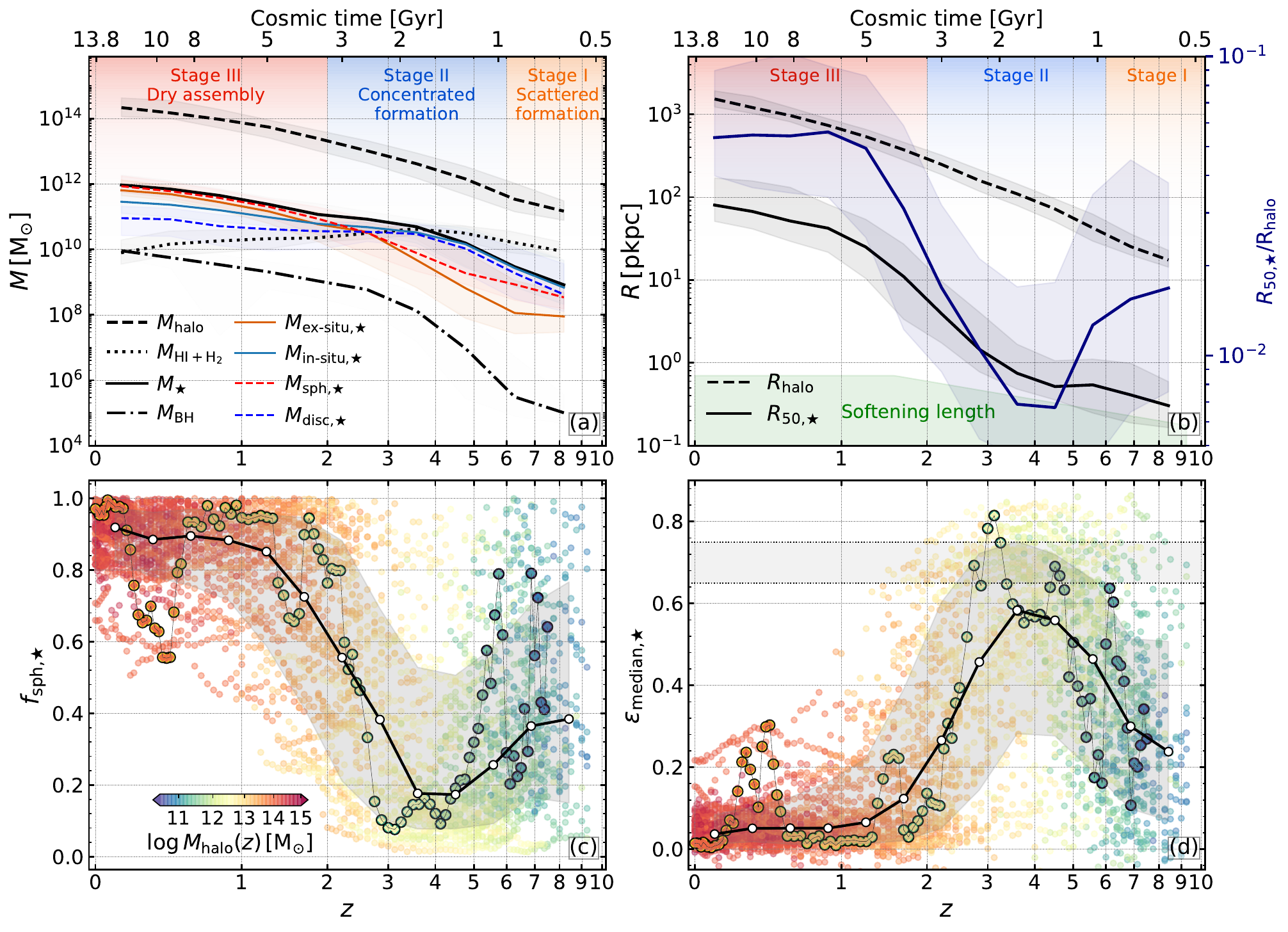}
    \caption{
    {\figem Evolution of the sample of BCGs.}
    The properties displayed are {\figem (a)}, masses of different components, 
    {\figem (b)}, radii of halo and stellar system, and the ratio
    $R_{\rm 50,\star}/R_{\rm halo}$ (right $y$-axis),
    {\figem (c)}, spheroid-to-total stellar mass ratio,
    and {\figem (d)}, median stellar circularity (eq.~\ref{eq.circularity}).
    The main curves show the median of each property
    across the sample of BCG progenitors, as a function of $z$ along the main progenitor branch,
    with the shaded region indicating the $16^{\rm th}$--$84^{\rm th}$ 
    percentile range.
    In {\figem (c)} and {\figem (d)}, the black curve with white circles shows
    the sample median. Coloured circles represent individual BCG progenitors,
    with colour indicating $M_{\rm halo}$ at that redshift.
    The thin grey curve connects the outlined circles for the example BCG shown
    in Figs.~\ref{fig:Image} and \ref{fig:Image_evolution}. 
    The green band in {\figem (b)} indicates the scales below the 
    gravitational softening length.
    The horizontal shaded region in {\figem (d)} marks
    a range of $\epsilon_{\rm median,\star} \in [0.65,0.75]$.
    The three stages defined in this work to separate the assembly of BCGs 
    are indicated in the top panels (see \S\ref{ssec:three-stage-evolution}
    for details).
    }
    \label{fig:Three_stages_evolution}
\end{figure*}

Motivated by the evolutionary pattern of the example galaxy in Fig.~\ref{fig:Image_evolution},
we stack the assembly histories of all BCGs in our sample along their main progenitor branches 
so that short-timescale fluctuations are averaged out and the main trends in 
the assembly of BCGs can be revealed. 
In Fig.~\ref{fig:Three_stages_evolution}, we show the median evolution of 
masses (panel a), radii (panel b), and the two dynamical metrics (panels c, d).

Based on the spatial extent of the stellar distribution, we define the 
three stages of BCG assembly, and summarize the main features of each stage 
as follows.
\begin{enumerate}
\item {\texteem Stage of scattered formation} (Stage I,
    $z \gtrsim 6$), in which 
    $R_{50,\star}/R_{\rm halo} \gtrsim 0.02$, the typical value for 
    star-forming galaxies at $z \approx 0$ \citep{kravtsovSizeVirialRadiusRelation2013,somervilleRelationshipGalaxyDark2018}. 
    A BCG during this stage has a small physical size of 
    $R_{50,\star} \approx 0.8\pKpc$.
    The morphology is irregular, clumpy and elongated. 
    Stellar dynamics are hot, manifested as a combination of a bulge and a thick disc 
    characterized by $f_{\rm sph,\star} \approx 0.4$ and $\epsilon_{\rm median,\star} \approx 0.2$.
    Star formation is bursty, associated with 
    fluctuations in
    galaxy size and dynamical metrics.
\item {\texteem Stage of concentrated formation} (Stage II,
    $2 \lesssim z \lesssim 6$), 
    in which $R_{50,\star}/R_{\rm halo}$ contracts from $\approx 0.02$
    to a minimum of $\approx 0.007$, before it re-expands.
    Compared to the previous stage, the physical size is similar, 
    the morphology is more regular, and stellar dynamics are colder.
    The values of $f_{\rm sph,\star} \approx 0.2$ and $\epsilon_{\rm median,\star} 
    \approx 0.6$ indicate the dominance of a thick disc.
    Star formation transitions from bursty to steady during this stage, 
    and fluctuations in galaxy size and stellar dynamics are weakened.
\item {\texteem Stage of dry assembly} (Stage III, $z \lesssim 2$), 
    in which $R_{50,\star}/R_{\rm halo}$ increases again to $\gtrsim 0.02$,
    restoring the high value found during Stage I.
    The stellar envelope extends smoothly up to $\approx 100\pKpc$,
    with obvious elongation. 
    Stellar dynamics become hot again, with a bulge component dominating 
    the total stellar mass. The dry channel, i.e.
    accretion of {\extword ex situ} stars from merging satellites, becomes
    the dominant channel
    for the growth of stellar mass, accompanied by merger-induced 
    fluctuations in {\extword in situ} star formation,
    galaxy size, and stellar dynamics.
\end{enumerate}

We note that the existence of the above `three-stage' pattern is not a result 
of the numerical resolution or the specific AGN feedback model of the 
simulation examined in this paper. As shown in Appendix~\ref{app:test_convergence},
changing the numerical resolution or the AGN feedback model only changes the 
quantitative details while preserving the qualitative 
characteristics of the stages.
The three-stage pattern, as well as the systematic variation of galaxy properties 
across the stages, implies that stars assembled in BCGs have diverse origins.
In the following, we present an anatomical study by dissecting the stellar component
of BCGs according to the origin of their stars.

\begin{figure*} \centering
    \includegraphics[width=0.85\textwidth]{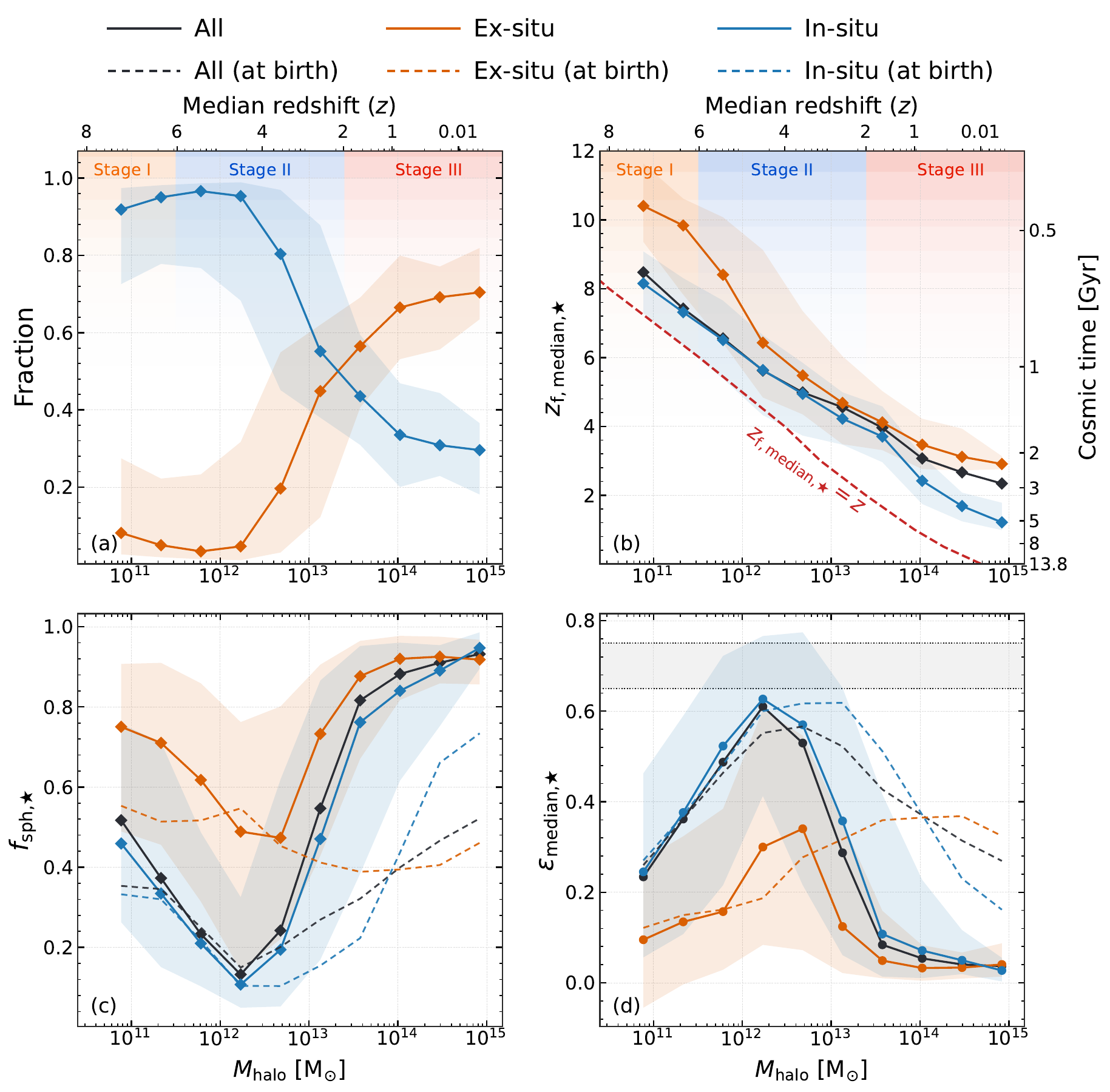}
    \caption{{\figem Origin of stars in BCGs and their progenitors.}
    Each curve in the figure is obtained by binning the $M_{\rm halo}$ 
    of haloes hosting galaxies in the main progenitor branches of all BCGs 
    in our sample, measuring the corresponding property for each progenitor,
    and taking the median of the property 
    among the galaxies within each bin.
    The shaded region around a curve indicates the $16^{\rm th}$--$84^{\rm th}$ percentile range of the property within each bin.
    The median $z$ within each bin is indicated along the top
    axes of the upper row.
    Each panel shows the properties related to a specific aspect
    for the origin of the stars: 
    {\figem (a)}, mass fractions of {\extword in situ} and {\extword ex situ} stars ($f_{\text{in-situ},\star}$ and $f_{\text{ex-situ},\star}$),
    {\figem (b)}, median formation redshift of stars ($z_{\rm f,median,\star}$),
    {\figem (c)}, {\figem (d)}, spheroid-to-total mass ratio ($f_{\rm sph,\star}$) and the median circularity ($\epsilon_{\rm median,\star}$), 
    determined by the kinematic decomposition at $z$ or at birth time.
    Throughout this figure, solid curves show the properties of all stars (black), {\extword in situ} (blue), and {\extword ex situ} stars (orange)
    evaluated at a given redshift $z$, while dashed curves show the properties of the same stars evaluated at their birth time.
    In {\figem (b)}, the red dashed line indicates the lower bound
    of the formation redshift, $z_{\rm f,median,\star} = z$
    (i.e. the redshift at which the galaxy is identified).
    In {\figem (d)}, the grey horizontal band indicates the
    range of $\epsilon_{\rm median,\star} = 0.65$--$0.75$.
    The three stages of BCG assembly are marked in the upper row.
    The figure shows when, where and how stars assembled in the BCGs
    at a given redshift $z$ were formed. See \S\ref{ssec:disection}
    for details.
    }
    \label{fig:Morphology_type_different_component}
\end{figure*}

\begin{figure} \centering
    \includegraphics[width=\columnwidth]{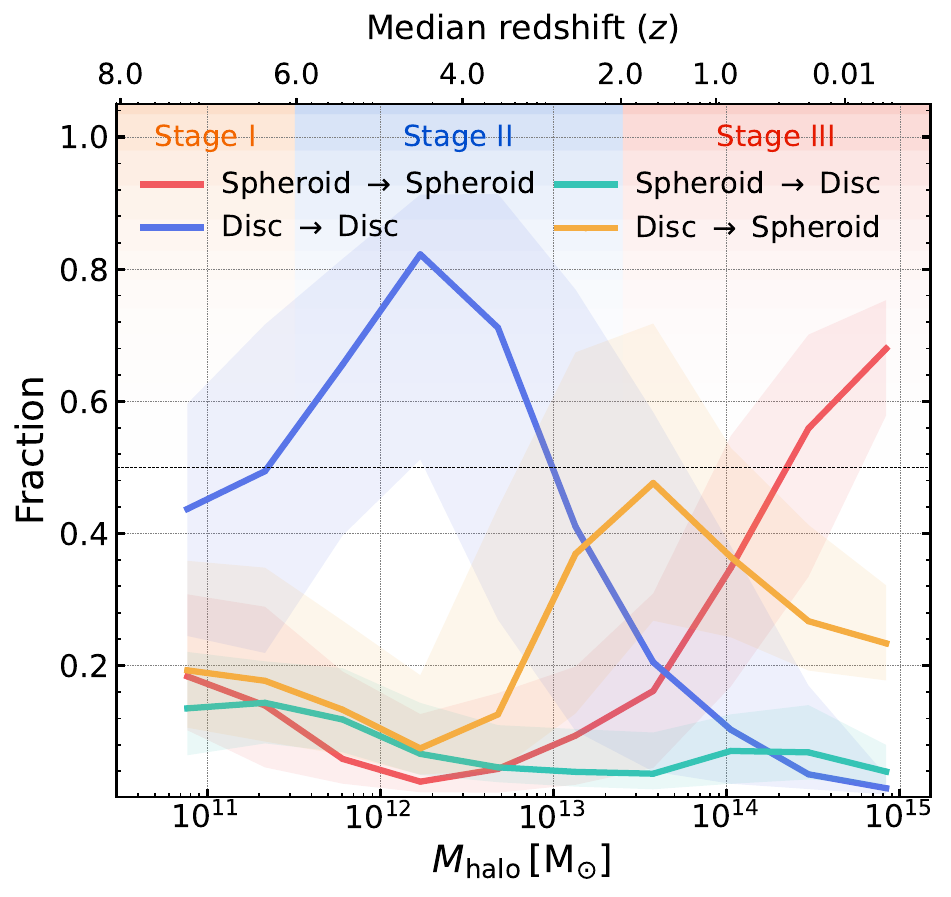}
    \caption{
    {\figem Fractions of stellar mass with {\extword in situ} origin in the four pathways
    of kinematic transformation.}
    Similar to Fig.~\ref{fig:Morphology_type_different_component}, the results 
    here are the median and $16^{\rm th}$--$84^{\rm th}$ percentile
    range in bins of $M_{\rm halo}$ obtained among galaxies in the main progenitor
    branches of all BCGs in our sample, with median $z$ 
    in each bin indicated along the top axis.
    The four possible pathways for each star at $z$ are defined based on its 
    kinematic state (in spheroid or disc) at $z$ and at birth.
    The three stages of BCG assembly are indicated in the figure.
    The intrinsic hotness acquired by {\extword in situ} stars at
    birth dominates the kinematic states of these stars during most of the
    lifetimes of BCG progenitors.
    The transformation pathway `disc $\rightarrow$ spheroid' becomes 
    significant at $M_{\rm halo} \sim 10^{13}\Msun$ and 
    dominant at the end of Stage II, while the pathway `spheroid $\rightarrow$ spheroid' takes over at higher $M_{\rm halo}$
    and becomes dominant at the end of Stage III.
    See \S\ref{ssec:disection} for details.
    }
    \label{fig:Forming_hot_or_not_new}
\end{figure}

\subsection{Dissecting the formation: when, where and how the stars are born}
\label{ssec:disection}


We follow the classification method described in \S\ref{ssec:properties} to 
dissect the set of stars $\{S\}$ in a galaxy $G$ at a redshift $z$
into the components with {\extword in situ} and {\extword ex situ} origins,
and we reduce these components to a number of descriptors for the dissection.
The first descriptor is $f_{\text{in-situ},\star}$, defined as the mass fraction 
of stars with {\extword in situ} origin among $\{S\}$; the complement,
$f_{\text{ex-situ},\star} \equiv 1-f_{\text{in-situ},\star}$, is the mass
fraction of {\extword ex situ} stars.
The second descriptor is $z_{\rm f,median,\star}$, defined as the mass-weighted 
median of $z_{\rm f}$ among $\{S\}$. To account for different formation histories 
of {\extword in situ} and {\extword ex situ} stars, we also evaluate
$z_{\rm f,median,\star}$ separately for {\extword in situ} and {\extword ex situ}
components. 

We also define descriptors for the dynamics of the stellar component.
As suggested by Fig.~\ref{fig:Three_stages_evolution}(c), stars born cold may later be dynamically heated, 
so that the dynamical metrics ($\epsilon_{\rm median,\star}$ and 
$f_{\rm sph,\star}$) evaluated at a redshift $z$ do not necessarily reflect the 
dynamics of stars at birth. 
We thus extend the definition of the dynamical metrics for a target set of stars 
assembled in a galaxy at $z$ using their dynamical states at birth:
we estimate the circularity ($\epsilon_{\rm circ}$) of each stellar particle at its 
formation time relative to the host galaxy at that time;
we then take the mass-weighted median of $\epsilon_{\rm circ}$ among the stars in the target 
set to get their median circularity ($\epsilon_{\rm median,\star}$) at birth. 
The evaluation of $\epsilon_{\rm circ}$  can be performed separately for the 
{\extword in situ} and {\extword ex situ} stars, or for them together.
We exclude from our analysis the stellar particles formed in
unbound gas (i.e. they are not bound to any galaxy at the time of their birth), 
for which the circularity ($\epsilon_{\rm circ}$) cannot be defined;
these stars constitute a very small fraction (about $1\%$) of the total stellar
mass of galaxies in our sample, and our results thus apply to the vast
majority of stars in BCGs.

Similarly, we tag each star as a spheroid star or not at its birth time
using its $\epsilon_{\rm circ}$ and the circularity distribution of stars of the host
galaxy at that time: a star is tagged as a spheroid star if $\epsilon_{\rm circ} \leq 0$;
for $\epsilon_{\rm circ} > 0$, the probability of being spheroid is estimated by mirroring the $\epsilon_{\rm circ}<0$ part of the circularity distribution, and the tag is assigned by Monte Carlo sampling based on this probability.
The mass fraction of stars tagged as spheroid among the target set
is then evaluated  to get their spheroid-to-total ratio ($f_{\rm sph,\star}$) at birth.
We only consider galaxies with at least 50 stars within $2R_{\rm 50,\star}$ at the formation time 
of the stars in the target set to ensure the accuracy of the derived $\epsilon_{\rm circ}$ and $f_{\rm sph,\star}$ at birth. 
Together, these descriptors provide a comprehensive view of when (by $z_{\rm f,median,\star}$), 
where (quantified by $f_{\text{in-situ},\star}$ and $f_{\text{ex-situ},\star}$), and how (by 
$\epsilon_{\rm median,\star}$ and $f_{\rm sph,\star}$ at birth) the 
stars in a galaxy were born.

Fig.~\ref{fig:Morphology_type_different_component} shows the evolution of these 
descriptors along the main progenitor branches of the BCGs in our sample.
Here we use $M_{\rm halo}$ instead of time as the horizontal axis, 
given the role of $M_{\rm halo}$ in determining the properties of galaxies
(see \S\ref{ssec:three-stage-evolution}; see also 
\citealt{Dekelcoolflowshockheating2006,ClauwensThreePhasesGalaxy2018,
Dekelmassthresholddisk2020,lapinerWetCompactionBlue2023}). 
For this purpose, for all 
the BCGs in our sample, we collect all progenitors whose $M_{\rm halo}$ 
falls within a given bin of $M_{\rm halo}$, compute the median and 
percentiles of each of the above descriptors among these progenitors,
and show the results in the corresponding panel of Fig.~\ref{fig:Morphology_type_different_component}.
For reference, we also show the median redshift of the progenitors in each 
$M_{\rm halo}$ bin along the upper axis of each panel in the upper row.

The {\extword in situ} fraction, $f_{\text{in-situ},\star}$, exhibits a high plateau
during Stage I and early Stage II, a sharp drop at late Stage II, and eventually 
a low plateau during late Stage III (Fig.~\ref{fig:Morphology_type_different_component}a). 
Such an evolutionary pattern of $f_{\text{in-situ},\star}$ is driven by changes 
in the dominant site of star formation in the progenitors of BCGs: 
at $M_{\rm halo} \lesssim 10^{12}\Msun$, the high efficiency of 
{\extword in situ} star formation sustains the high plateau of
$f_{\text{in-situ},\star} \approx 0.9$; the extreme compactness at 
$M_{\rm halo} \sim 10^{12}\Msun$ during Stage II and the resulting high 
efficiency of {\extword in situ} star formation \citep[e.g.][]{wangGravitationalPotentialDrives2026}
make $f_{\text{in-situ},\star}$ increase further on top of the high plateau;
at $M_{\rm halo} \gtrsim 10^{13}\Msun$,
star formation is suppressed in the inner region of the galaxy
(see \S\ref{ssec:dissipation} and Fig.~\ref{fig:Profile}b, d 
for more details), and more stars are being accreted from satellites
than being formed in the galaxy (see Fig.~\ref{fig:Three_stages_evolution}a),
leading to a sharp decrease of $f_{\text{in-situ},\star}$ and eventually to
the dominance of {\extword ex situ} stars, with $f_{\text{ex-situ},\star} \approx 0.7$ in
the BCGs at $z \approx 0$ \citep{RodrigueexsitufractionIllustris2016,QuEAGLEgalaxyASSEMBLY2017,ClauwensThreePhasesGalaxy2018}.

The formation redshift, $z_{\rm f,median,\star}$, is a useful diagnostic
for stellar archaeology (Fig.~\ref{fig:Morphology_type_different_component}b). 
{\extword In situ} stars have a nearly constant difference of
$z_{\rm f,median,\star} - z \approx 1$, indicating that star formation is active 
in the central galaxy. This is also true for Stage III ($z \lesssim 2$), 
in which {\extword in situ} star formation continues to occur at large radii
(see \S\ref{ssec:dissipation} and Fig.~\ref{fig:Profile}b).
The difference between the cosmic time (right axis) at $z$ and that 
at $z_{\rm f,median,\star}$ gives the median {\extword in situ} stellar age,
which increases as the BCG evolves. 
The reason behind such an increase of
stellar age is that stars that have already formed become progressively older with
time and a declining specific star formation rate (sSFR) adds new stars at
a progressively lower specific rate \citep{behrooziAVERAGESTARFORMATION2013,
MadauCosmicStarFormationHistory2014}.
{\extword Ex situ} stars are older than the {\extword in situ} stars, reflecting the suppression
of star formation in satellites by the dense environment in and around 
the host halo.
BCGs at $z \approx 0$ are dominated by old stars, with a median formation
redshift of $z_{\rm f,median,\star} \approx$ 2.3 and a median stellar age
of about $10.9\Gyr$.

A comparison between the dynamical metrics ($f_{\rm sph,\star}$
and $\epsilon_{\rm median,\star}$) of {\extword in situ} stars at
any redshift $z$ and at birth (Fig.~\ref{fig:Morphology_type_different_component}c, d) 
yields the important result that the hot dynamics of stars during the early epochs
are intrinsic.
At $z \gtrsim 2$ (Stages I and II),
$f_{\rm sph,\star}$ and $\epsilon_{\rm median,\star}$ of {\extword in situ}
stars (solid lines) closely follow those at birth (dashed lines), suggesting that both
the hot dynamics of these stars and the trend of decreasing hotness 
with time were established when the stars were born.
This conclusion also holds for the overall stellar population of BCGs, as 
the {\extword in situ} stars dominate the stellar mass at these epochs.
The evolution of dynamical metrics of BCGs (Fig.~\ref{fig:Three_stages_evolution}c, d) 
at high $z$ is thus not a result of the dynamical 
heating of stars that are born cold, nor a result of the hot orbits of 
stars accreted from merging satellites. At $z \lesssim 2$ (Stage III), 
however, the dynamical hotness of {\extword in situ} stars has a mixed
origin, with post-formation mechanisms further heating the stars beyond 
the hotness acquired at birth, as seen from the divergent paths of 
$f_{\rm sph,\star}$ and $\epsilon_{\rm median,\star}$ between the 
birth (dashed lines) and current epochs (solid lines). These conclusions are similar to those reached 
by \citet[see their Fig.~2]{mccluskeyDiscSettlingDynamical2024} for
{\extword in situ} stars in MW-like galaxies. Using {\softwarestyle Fire-2} simulations,
those authors found that
ancient stars are formed with negligible rotation and remain hot afterwards
and that stars formed at later epochs acquire hotness through 
dynamical heating. Similar conclusions were reached by \citet{BrookFeedbackangular2012}, \citet{BirdInsideTracingAssembly2013} and \citet{navarroAssemblyMilkyWay2018}.

In contrast, the {\extword ex situ} stars have birth-time hotness
(orange dashed curves in Fig.~\ref{fig:Morphology_type_different_component}c, d) higher than that of the {\extword in situ} stars during Stages I and II
(blue dashed curves),
a consequence of the lower $M_{\rm halo}$ of the satellites that prevents 
them from entering their own stages of concentrated formation.
The intrinsic hotness of {\extword ex situ} stars also leaves little room for further heating during mergers, and their hotness remains largely unchanged
when they are accreted onto the central galaxy (orange solid curves).
The conclusion that stars in BCGs during Stages I and II acquire most of their 
hotness at birth thus also holds when including {\extword ex situ} stars.
At $z \lesssim 4$, the continuous decline of intrinsic hotness
makes {\extword ex situ} stars more susceptible to dynamical heating during their
accretion onto the central galaxy, leading to the divergent evolution
of their hotness compared to their birth-time values.
Interestingly, the evolution of $f_{\rm sph,\star}$ and $\epsilon_{\rm median,\star}$ 
of {\extword ex situ} stars (solid orange curves in
Fig.~\ref{fig:Morphology_type_different_component}c, d)
exhibits a pattern resembling, albeit less pronounced than,
that of {\extword in situ} stars, with a reversal of monotonicity at $M_{\rm halo} \sim 10^{12}\Msun$.
This pattern likely arises from the alignment between the orbits of gas inflowing 
to the central galaxy and those of merging satellites 
\citep[e.g.][]{ShaoMultiplicityAnisotropyGalactic2018},
and the stabilization of the disc orientation of the central galaxy in Stage II 
that allows the alignment signal to surpass the randomness.
In fact, the dynamics of {\extword ex situ} stars become slightly colder at $z \approx 4$
after being accreted, likely reflecting such a transfer of orbital angular momentum from 
merging satellites to their central galaxy.

To quantify the relative importance of the channels that shape the stellar dynamics, 
we separate the transformation pathways 
that lead to each dynamical component of the {\extword in situ} stars in a BCG progenitor.
Similarly to the procedure used to obtain Fig.~\ref{fig:Morphology_type_different_component}, 
we collect {\extword in situ} stellar particles within $2R_{\rm 50,\star}$ of a BCG progenitor
at $z$, and find the dynamical category (spheroid or disc) at birth and at 
the current redshift $z$ for each particle. We classify 
{\extword in situ} stellar particles into four pathways based on their birth and current
dynamical categories:
\begin{enumerate}
    \item `spheroid $\rightarrow$ spheroid', for stars in the spheroid both at birth
    and at $z$.
    \item `disc $\rightarrow$ spheroid', for stars born in the disc but dynamically 
    heated into the spheroid.
    \item `disc $\rightarrow$ disc', for stars in the disc both at birth and at $z$.
    \item `spheroid $\rightarrow$ disc', for stars born in the spheroid but dynamically
    cooled into the disc.
\end{enumerate}
Pathways (i) and (ii) represent two origins of dynamical hotness, `born hot'
and `transformed hot', respectively \citep[see also][]{ceverinoHighredshiftClumpyDiscs2010,RodriguezGomezMorphologyMergers2017,TacchellaMorphologyStarFormation2019,wangGasphaseMetallicityProfiles2022,wangOriginExponentialStarforming2022,
moTwophaseModelGalaxy2024}. 
Note that stars belonging to the `disc' category still maintain a certain
level of hotness, as a BCG almost never possesses a thin disc during its 
formation (see \S\ref{ssec:three-stage-evolution}).
The mass fraction of {\extword in situ} stars following each pathway is then computed
for each BCG progenitor at any $z$, with the sum of the four fractions equal 
to unity by construction.

In Fig.~\ref{fig:Forming_hot_or_not_new}, we show the mass fraction of stars 
following each pathway, obtained by using BCG progenitors 
within each bin of $M_{\rm halo}$. This figure shows that the majority of the {\extword in situ}
stars are in the same dynamical category at birth and at $z$ (`spheroid $\rightarrow$ spheroid' and `disc $\rightarrow$ disc')
during Stage I and early Stage II.
The transformation pathway, `disc $\rightarrow$ spheroid', 
rises significantly during Stage II and becomes dominant towards its end.
The pathway `spheroid $\rightarrow$ disc' contributes a minor fraction
at all epochs, consistent with the fact that dissipationless particles lack a 
channel for losing the energy in random motions.
Interestingly, stars that are `born hot' (i.e. following the 
`spheroid $\rightarrow$ spheroid' pathway) overtake `disc $\rightarrow$ spheroid' 
at late Stage III.
This indicates that {\extword in situ} star formation continues to occur in the
outskirts of the BCGs whose centres have been quenched, creating a condition resembling Stage I
in which stars form scattered in space with intrinsically hot dynamics.
Such a scattered formation at late epochs is indeed seen from the clumps of stars 
at large radii in the example galaxy (blue clouds in Fig.~\ref{fig:Image}a, d).
While the classical paradigm of galaxy formation attributes the hotness of BCGs
primarily to accreted stars \citep[e.g.][]{NaabMinorMergersMassive2009,RodriguezGomezMorphologyMergers2017}, our results complement this view by
highlighting that the {\extword in situ} stars born at late epochs are also hot and that
such hotness is intrinsic.
The presence of these late-epoch, dynamically
hot {\extword in situ} stars may be related to the ineffectiveness of the
AGN feedback to quench spatially extended star formation in the host galaxy. 
In Appendix~\ref{app:test_convergence}, we examine another simulation 
of the {\softwarestyle Colibre} project, which employs a hybrid-AGN 
model with additional feedback from kinetic jets. 
This simulation shows reduced galaxy sizes in Stage III, suggesting that 
AGN feedback can modify the amount of stars formed in the outskirts of 
BCGs.

As BCGs at low $z$ have extended stellar envelopes, the relative contributions 
of the four pathways are expected to depend on the definition of galaxy 
boundaries. In Appendix~\ref{app:boundary}, we examine the sensitivity of
the above results to changes in the definition of galaxy boundaries. We
find that the `born hot' fraction of {\extword in situ} stars increases with the radius
used to define the galaxy boundary, while other qualitative trends remain unchanged.



The above analyses show that dynamical heating is effective only during certain 
periods of BCG formation. In the following subsection, we measure the effects of 
dynamical heating and identify the conditions under which dynamical heating 
operates effectively.

\begin{figure} \centering
    \includegraphics[width=0.47\textwidth]{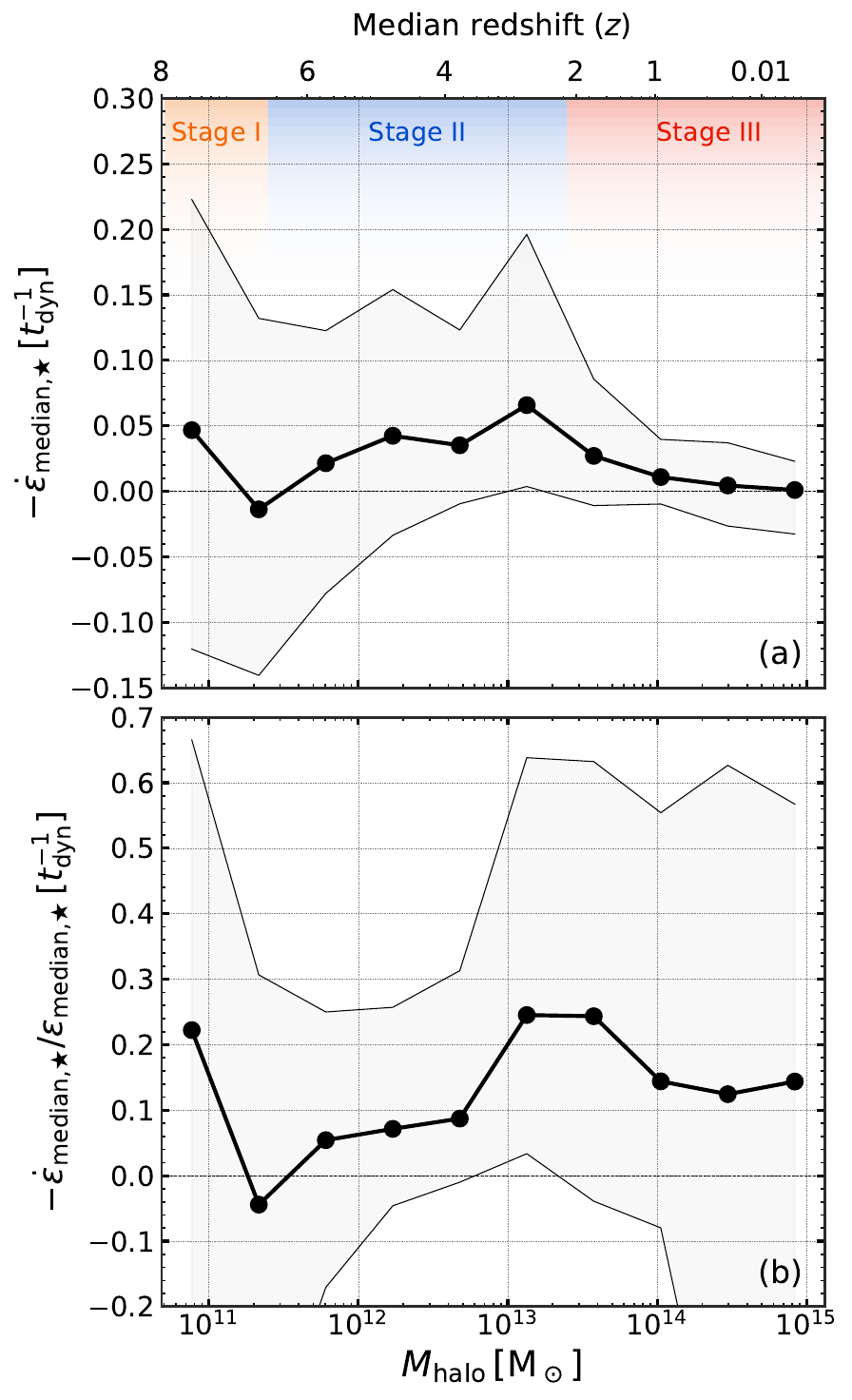}
    \caption{{\figem Rate and specific rate of dynamical heating of {\extword in situ}
    stars.}
    Here the heating rate (HR) and specific heating rate (sHR) are measured
    as the rate and relative rate, respectively, at which the dynamical
    metric, $\epsilon_{\rm median,\star}$, decreases, and are shown
    in panels {\figem (a)} and {\figem (b)}, respectively.
    Similar to Fig.~\ref{fig:Morphology_type_different_component}, the results 
    here are the median and $16^{\rm th}$--$84^{\rm th}$ percentile
    range in bins of $M_{\rm halo}$ obtained among galaxies in the main progenitor 
    branches of all BCGs in our sample, with median $z$ 
    in each bin indicated along the top axis.
    Both rates are shown in units of $t_{\rm dyn}^{-1}$, where $t_{\rm dyn}$
    is the dynamical timescale of the host halo.
    The three stages of BCG assembly are indicated. 
    The results obtained using the metric $f_{\rm sph,\star}$ are similar 
    and are not shown.
    }
    \label{fig:DYNAMIC_HEATING_degree}
\end{figure}

\begin{figure} \centering
    \includegraphics[width=0.47\textwidth]{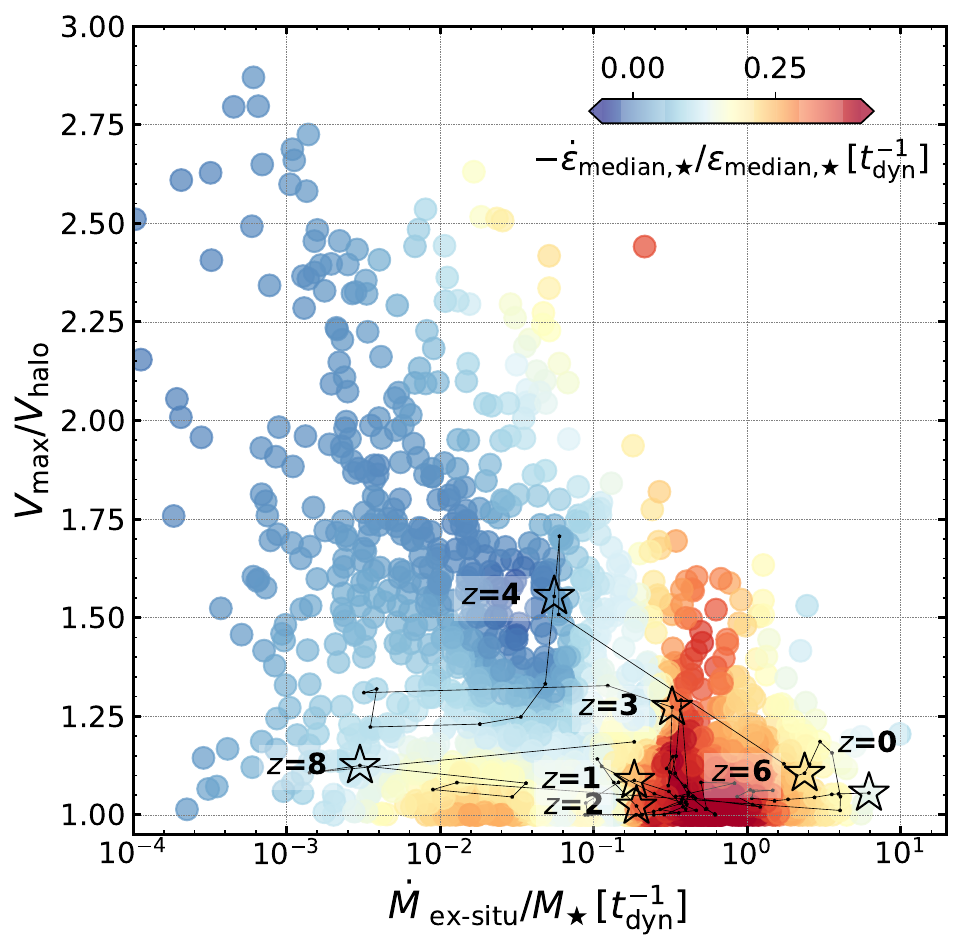}
    \caption{{\figem Physical conditions for effective dynamical heating.}
    Color indicates the specific heating rate (sHR) in the plane of the specific 
    growth rate of the {\extword ex situ} stellar mass
    ($\dot{M}_{\rm ex-situ}/M_\star$) and mass concentration
    ($V_{\rm max}/V_{\rm halo}$; computed using both baryons and dark 
    matter), smoothed using the {\softwarestyle Loess} algorithm to reveal the
    trend \citep{clevelandRobustLocallyWeighted1979,Cappellari2013}.
    The evolutionary track of the example galaxy shown in Figs.~\ref{fig:Image}
    and \ref{fig:Image_evolution}
    is represented by a thin curve, with hollow star symbols
    indicating specific redshifts along the track.     
    Each dot shows the main-branch progenitor at a snapshot of one of the 42 BCGs 
    in our sample.
    }
    \label{fig:DYNAMIC_HEATING_physics}
\end{figure}

\subsection{The role of dynamical heating}
\label{ssec:dynamical_heating}

We quantify the effect of dynamical heating by measuring the `heating' rate (HR),
defined as the rate, $-\dot{\epsilon}_{\rm median,\star}$, at which
the dynamical metric $-\epsilon_{\rm median,\star}$ increases with time
(with a negative sign taken so that positive values reflect dynamical heating).
For this purpose, we collect the {\extword in situ} stellar
particles bound within $2R_{\rm 50,\star}$ of a target galaxy at a target 
snapshot.
We use these particles to determine the normal direction of the galactic disc,
and to compute the dynamical metric $\epsilon_{\rm median,\star}$ at the target 
snapshot, following the procedure described in \S\ref{ssec:properties}.
The same set of particles is then traced forward in time to a snapshot that 
is one dynamical timescale ($t_{\rm dyn}$, evaluated at the target snapshot) 
later than the target snapshot, and the disc normal direction and
$\epsilon_{\rm median,\star}$ are re-computed using these particles at that 
later snapshot.
The HR is then defined as the difference of $-\epsilon_{\rm median,\star}$
between the two snapshots, divided by the time interval between the 
two snapshots.
At low redshift, we use $z=0$ as the later snapshot when the time remaining
until $z=0$ is shorter than $t_{\rm dyn}$.
Correspondingly, we define the specific heating rate (sHR) as 
$-\dot{\epsilon}_{\rm median,\star}/\epsilon_{\rm median,\star}$.
Definitions of HR and sHR using $f_{\rm sph,\star}$ as the dynamical metric
yield similar results, and are thus not shown here for brevity.


In Fig.~\ref{fig:DYNAMIC_HEATING_degree}, we show the evolution of the HR and sHR 
as functions of $M_{\rm halo}$ along the main progenitor branches of the BCGs. 
The median $-\dot{\epsilon}_{\rm median,\star}$ is positive in nearly all halo
mass bins, indicating net heating of {\extword in situ} stars in those bins. The evolution of the HR and sHR,
and their variations between individual BCGs, again exhibit three distinct 
phases that align with the three stages defined in 
\S\ref{ssec:three-stage-evolution}. The median sHR is high during early Stage I, becomes low towards the end of Stage I and remains low during Stage II, and rises again towards the end of Stage II and in Stage III.
The scatter in sHR among BCGs, as seen from the shaded region
around the median curve, shows a similar trend, being larger during Stages I and III but smaller during Stage II.

We note that, since the disc normal direction is re-computed at the 
later snapshot in the definition of heating rate, the measured heating
would miss the change of the normal direction itself.
We have repeated the measurement using a fixed disc normal direction defined 
at the target snapshot, and found a larger average sHR for BCGs in Stages 
I and III; the qualitative conclusions, however, remain unchanged.

To interpret these results, we compare two timescales. The first 
is the heating timescale for a positive sHR,
$t_{\rm heat} \equiv {\rm sHR}^{-1}$, over which the dynamical state of the
stellar particles residing within $2R_{\rm 50,\star}$ at a given epoch is
substantially altered by dynamical heating. The second is the
star-formation timescale, $t_{\rm SF} \equiv {\rm sSFR}^{-1}$, over which
the stellar population is renewed by newly formed stars. The dynamical state
measured at a later epoch is the mass-weighted combination of the heated,
pre-existing stars and the newly formed stars. If star formation is much 
slower than heating ($t_{\rm SF} \gg t_{\rm heat}$), the pre-existing
stars dominate the stellar population, and the dynamical state of the 
stellar population is an outcome of dynamical heating. If, instead, 
star formation is faster ($t_{\rm SF} \ll t_{\rm heat}$), 
the stellar population is renewed by star formation, and consequently,
the dynamical state of the stellar population is determined by the 
state of stars acquired at birth.

In Stage I, the median sHR is about $0.1 t_{\rm dyn}^{-1}$, indicating a
heating timescale of about
\begin{equation}
    t_{\rm heat} \equiv {\rm sHR}^{-1} \sim 10 t_{\rm dyn}(z)
    \approx H^{-1}(z) \equiv t_{\rm H}(z)\,,
\end{equation}
where $H(z)$ is the Hubble parameter and $t_{\rm H}(z)$ is the Hubble timescale
at redshift $z$.
Given the high specific growth rate of the halo mass
($\Gamma \sim 10 H$; see e.g. Fig.~1 of
\citealt{moTwophaseModelGalaxy2024}) and the moderately enhanced stellar
mass--halo mass ratio
\citep[e.g.][]{chenMassiveDarkMatter2023,wangJWSTMIRIReveals2025} at such high
redshifts, the specific star formation rate (sSFR) of the BCG progenitors
during Stage I is estimated to be ${\rm sSFR} \sim 10 H$ (see also
Fig.~11 of \citealt{chenTwophaseModelGalaxy2026} for a detailed
prediction and \citealt{ChaikinsmfsfrCOLIBRE2026} for the corresponding {\softwarestyle Colibre} prediction), yielding a star-formation timescale of
\begin{equation}
    t_{\rm SF} \equiv {\rm sSFR}^{-1} \sim 0.1 t_{\rm H}(z)
\end{equation}
that is one order of magnitude shorter than $t_{\rm heat}$.
At any epoch in Stage I, the stellar population is therefore 
dominated by newly formed stars; dynamical heating thus has not yet had 
enough time to modify their dynamics and dynamical hotness 
acquired at birth dominates.
Similar arguments apply in early Stage II, when the median sHR remains low
and heating has little effect on the dynamical hotness acquired at birth. These
analyses further support the conclusion that
intrinsic hotness dominates and post-formation heating has a limited effect during Stage I
and early Stage II, as found in \S\ref{ssec:disection}.
In contrast, the rise of the median sHR towards the end of Stage II, together with the quenching of star formation during Stage III, reverses the order of $t_{\rm heat}$ and $t_{\rm SF}$:
in this regime, the pre-existing stars are no longer diluted by
newly formed stars and thus dominate the stellar population, 
creating the conditions for dynamical heating to accumulate on 
pre-existing stars and determine their dynamical state.

To identify the physical origin of the evolutionary pattern 
of sHRs, we consider two factors, one external and one internal, that 
are believed to be the main causes of dynamical heating. 
The first factor is external perturbations, such as those exerted 
by merging satellites, close encounters, and accreted dark matter and gas, 
which all tend to isotropize the motion of stars in the galaxy
\citep[e.g.][]{
KazantzidisColdDarkMatterSubstructure2009,hopkinsMergersBulgeFormation2010,
RenaudEffectsSecularGrowth2025,WuEffectsOrbitalConfigurations2025,zhangDiversePhysicalOrigins2025}.
We use $\dot{M}_\text{ex-situ}/M_{\star}$, the specific growth rate of stellar mass contributed by stars with {\extword ex situ} origin,
as a proxy for the strength of external perturbations
\citep{ClauwensThreePhasesGalaxy2018}.
Similarly to sHR, this quantity is computed by a
finite difference of the {\extword ex situ} stellar mass assembled in the central
galaxy backward in time over a time interval of $t_{\rm dyn}$, 
followed by a division by the total stellar mass of the galaxy at the epoch 
in question.

The second factor is secular evolution, produced by more gradual processes, 
such as bar instabilities \citep[e.g.][]{MinchevNewMechanismRadial2010,grandVerticalDiscHeating2016}, 
spiral arms and clumps scattering stars
\citep[e.g.][]{BournaudThickDisksSpiral2009,TingShapeVerticalAction2026}, torques from the inner halo
misaligned with the stellar distribution \citep[e.g.][]{WangUniversalDanceGalactic2026}, 
and feedback-induced `baryonic sloshing' \citep[e.g.][]{BlandHawthornTurbulentGasrichDisks2025}, 
all of which release a certain amount of gravitational energy that heats the stellar 
dynamics.
We quantify the effect of this factor using the concentration 
of the matter distribution, $V_{\rm max}/V_{\rm halo}$, where $V_{\rm max}$ is 
the maximum circular velocity obtained from the rotation curve
and $V_{\rm halo}$ is the virial velocity of the host halo.
As concluded by \citet[see their \S4]{hopkinsWhatCausesFormation2023}, 
a sufficiently concentrated profile prevents the destructive
modes of perturbation from growing, thus suppressing the heating by
these perturbations. 

We follow the two-dimensional diagnostics of \citet[see their fig.~3]{moTwophaseModelGalaxy2024} 
to combine $\dot{M}_\text{ex-situ}/M_{\star}$
and $V_{\rm max}/V_{\rm halo}$ to form a two-dimensional plane, and we plot 
the positions of BCGs at all snapshots in their history in this plane, 
color-coded by the sHRs (Fig.~\ref{fig:DYNAMIC_HEATING_physics}).
Distinct groups of BCG progenitors can be seen: 
a population with high sHRs at 
$\dot{M}_\text{ex-situ}/M_{\star} \gtrsim 0.1 t_{\rm dyn}^{-1}$;
a population with moderate sHRs at 
$\dot{M}_\text{ex-situ}/M_{\star} \lesssim 0.1 t_{\rm dyn}^{-1}$
and $V_{\rm max}/V_{\rm halo} \approx 1$; and a population with sHRs $\approx 0$ in 
the remaining region of the plane.
These results support the expectation that dynamical heating of BCG progenitors
is mainly driven by external perturbations and secondarily by internal 
secular evolution. 
A small population with low sHRs is found at $\dot{M}_\text{ex-situ}/M_{\star} \sim 10 t_{\rm dyn}^{-1}$,
likely reflecting the transfer of orbital angular momentum
from a merging satellite whose orbit is aligned with the spin of 
the central galaxy \citep[e.g.][]{ZengMassivediskform2021}.

We use this diagnostic plane, together with the evolutionary tracks of BCGs 
within it, to interpret the stages of dynamical heating. For this, we overlay 
the evolutionary track of 
the example BCG (see Figs.~\ref{fig:Image} and \ref{fig:Image_evolution}) on the diagram, and mark the positions 
of this BCG in the diagram at a number of redshifts 
(paths anchored to star markers in Fig.~\ref{fig:DYNAMIC_HEATING_physics}).
During Stage I, rapid oscillation of $\dot{M}_\text{ex-situ}/M_{\star}$ along the 
track indicates episodes of major mergers that perturb the BCG progenitor, causing 
large variation in sHR and positive net sHR (Fig.~\ref{fig:DYNAMIC_HEATING_degree}b).
Interestingly, large scatter in HR and sHR towards negative values
can be seen (shaded regions in Fig.~\ref{fig:DYNAMIC_HEATING_degree}),
indicating the existence of periods during which the dynamics of 
the galaxies become colder.
Such periods may reflect the violent redistribution of angular momentum
during mergers, which can lead to temporarily aligned orbits among the 
{\extword in situ} stars and thus a temporary increase in ordered
rotation. Another possibility is the transfer of orbital angular momentum 
from a merging satellite, which may cause more persistent increases
of $\epsilon_{\rm median,\star}$ and thus negative sHR.
The relative importance of these two mechanisms is likely related to the 
masses of both the central galaxy and the merging satellite, which 
needs further investigation.

At $z \approx 3$--$4$,
the epochs at which $R_{\rm 50,\star}/R_{\rm halo}$ reaches its minimum 
throughout the assembly history of the BCG (Fig.~\ref{fig:Image_evolution}c), intense,
concentrated star formation builds up a stellar core with a mass comparable
to the stellar mass of the present-day Milky Way (Fig.~\ref{fig:Image_evolution}a) and a density comparable to that of a globular cluster,
lowers the {\extword ex situ} mass fraction,
and drives the galaxy to migrate towards the upper-left corner of the 
diagram. The high fraction and high density
of {\extword in situ} stars, and the high concentration of their spatial distribution,
create a condition that is highly resistant to both external perturbations
and internal instabilities, leading to a period of minimal 
dynamical heating and thus low sHR (Fig.~\ref{fig:DYNAMIC_HEATING_degree}b).
Such a dominance of {\extword in situ} stars and resistance to
perturbations also reduce the redistribution of angular momentum 
among {\extword in situ} stars and transfer of orbital angular momentum from
merging satellites, causing negative sHR to be rarer. 
As {\extword in situ} star formation becomes
substantially less active in Stage III, 
$\dot{M}_\text{ex-situ}/M_{\star}$ rises again, restoring large values and variations of sHR.

In summary, our findings show that the effectiveness of dynamical heating in 
the evolution of BCGs, as measured by the sHR (Fig.~\ref{fig:DYNAMIC_HEATING_degree}),
is largely determined by the rate and spatial distribution of star formation, 
while the dominance of dynamical heating over the intrinsic hotness acquired 
at birth is set by the ordering of the relevant timescales, 
$t_{\rm heat}$ and $t_{\rm SF}$. 
The dominance of intrinsic hotness at early epochs also implies that 
physical processes driving the formation of BCGs vary across the three 
stages; in particular, the acquisition of hotness at early epochs may 
be related to the failure of gas to dissipate the large-scale random motion before it is converted into stars, 
rather than to the post-formation heating of stars born out of globally 
dissipated gas. 

Our findings are consistent with \citet[see their processes ii and iii outlined in their \S5 and detailed in their \S7]{ClauwensThreePhasesGalaxy2018}, 
who analyzed the {\softwarestyle Eagle} simulation and concluded that bulge stars in galaxies with 
$M_\star \lesssim 10^{10}\Msun$ are predominantly {\extword in situ} stars,
and the establishment of the bulges is primarily driven by merger-triggered processes that 
either disrupt stellar discs formed {\extword in situ} (i.e. inject post-formation hotness into stars)
or induce hot dynamics of gas from which new stars are born (i.e. give birth to stars 
with intrinsic hotness); notably, our results extend this understanding 
and show that it is the latter, namely intrinsic hotness, that dominates 
the dynamics of stars in BCG progenitors in early epochs. 
Gas dissipation prior to star formation thus appears to play a crucial role in 
the formation and evolution of BCGs, as investigated below.

\begin{figure*} \centering
    \includegraphics[width=0.96\textwidth]{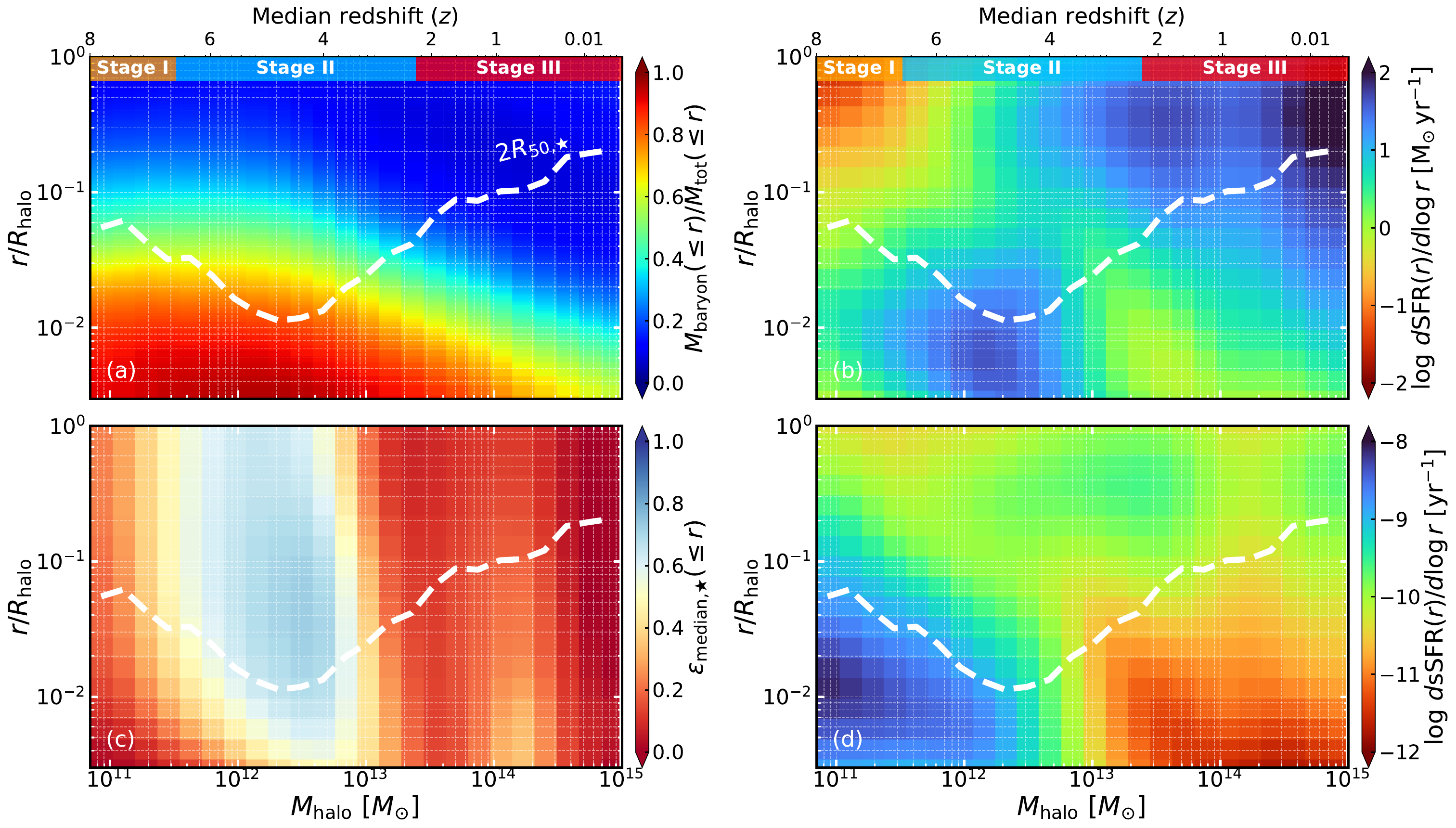}   
    \caption{{\figem Evolution of radial distribution of BCG progenitor properties.} 
    For each galaxy in the main progenitor branches of all BCGs in our sample,
    we obtain the baryon mass, $M_{\rm baryon}(<r)$, total mass, 
    $M_{\rm tot}(<r)$ (including baryonic and dark matter), 
    and median stellar circularity, $\epsilon_{\rm median,\star}(<r)$,
    enclosed within a galactocentric radius ($r$);
    we obtain the star formation rate (SFR) per logarithmic radial bin,
    $\dd{{\rm SFR}(r)}/\dd{\log r}$, and its specific value, 
    $\dd{{\rm sSFR}(r)}/\dd{\log r} \equiv \dd{{\rm SFR}(r)}/\dd{\log r} / M_\star$ 
    (with $M_{\star}$ being the stellar mass of the entire host galaxy)
    in each bin of $r$. 
    In each panel, the color scale encodes the value of one property as a function of $r$ (scaled by $R_{\rm halo}$
    of the halo hosting the galaxy) and $M_{\rm halo}$, obtained by averaging 
    the property at each $r$ over the galaxies in each bin of $M_{\rm halo}$, 
    with the median $z$ of galaxies in that bin indicated along the upper axis.
    The white dashed curve shows the median $2R_{\rm 50,\star}/R_{\rm halo}$
    in each halo mass bin.
    These distributions reveal the physical processes driving
    the three-stage assembly of BCGs. See \S\ref{ssec:dissipation}
    for details.
    }
    \label{fig:Profile}
\end{figure*}

\subsection{The possible role of gas dissipation}
\label{ssec:dissipation}




The scattered distribution of star formation during Stage I, as
explained in \citet{MaTwoPhaseFormationGalaxies2026}, can be attributed to the
dissipative processes that lead to the formation of sub-clouds at large radii
(relative to the virial radius of the host halo)
in a self-gravitating, gas-rich system. 
During Stage I, the host halo of a BCG is almost certainly in the phase of 
fast accretion (see fig.~B1 of \citealt{moTwophaseModelGalaxy2024}), with the mass 
of the halo rapidly increasing and the gravitational potential of the inner halo 
frequently perturbed by the accreted matter \citep{zhaoGrowthStructureDark2003}. 
The large amount of gas assembled during this phase, together with 
the effective cooling of halo gas at $M_{\rm halo} \lesssim 10^{12}\Msun$
(with the cooling timescale $t_{\rm cool} \lesssim$ the free-fall timescale 
$t_{\rm ff}$; see fig.~2 of \citealt{moTwophaseModelGalaxy2024}; 
see also \citealt{correaCooling2018a}),
maintains the central galaxy as a gas-rich system,
and implies a gas fraction within the halo (i.e. the ratio between 
gas mass within the halo and the halo mass) 
close to the cosmic baryon fraction,
$f_{\rm b} \equiv \Omega_{\rm b}/\Omega_{\rm m} = 0.16$
\citep[see also figs.~6 and 7 in][]{daviesCOLIBRE2026}. 
The high gas fraction indicates that self-gravitation of the gas is established
once it cools and shrinks to a radius of $r/R_{\rm halo} \approx 0.16$,
manifesting the galaxy as a spatially extended, self-gravitating cloud (SGC)
embedded in the host halo \citep[see \S3.3 of][]{moTwophaseModelGalaxy2024}.

Gravitational perturbations and supersonic shocks seed and amplify the density fluctuations, leading to the formation of dense sub-clouds with a Jeans mass of 
$M_{\rm J} \sim 10^7\Msun$ that are distributed over the SGC
\citep[see eq.~33 of][]{moTwophaseModelGalaxy2024}. 
Due to the high densities of the sub-clouds, collisions between sub-clouds and 
the drag force exerted by the surrounding gas on them are insignificant,
suppressing the `global' dissipation of the SGC and making 
the sub-clouds move ballistically in random orbits.
Local dissipation within individual sub-clouds, however, is expected to be highly
effective due to their high densities, leading to the formation of
individual star clusters that inherit the extended spatial distribution
of the sub-clouds, qualitatively consistent with
the clumpy morphology and the presence of stellar clumps at large radii in the 
example galaxy (Fig.~\ref{fig:Image}c, f). 
Anisotropy of gas accretion \citep{chenCircumgalacticMediumTraced2025,lyuObservationalEvidenceAnisotropic2026}, 
such as the presence of cold-gas filaments \citep[e.g.][]{keresHowGalaxiesGet2005,
dekelColdStreamsEarly2009}, 
may further enhance density contrasts, promote dissipation
at large radii, extend the spatial distribution of stars, and cause elongation of the stellar distribution 
along the filament
\citep[e.g.][]{mandelkerColdFilamentaryAccretion2018,MaTwoPhaseFormationGalaxies2026}.
This picture not only explains the scattered distribution of stars,
but also predicts the formation of dense objects such as globular 
clusters \citep{chenTwophaseModelGalaxy2025}, nuclear star clusters 
\citep[NSCs;][]{chenTwophaseModelGalaxy2026}, and BHs with episodes of 
super-Eddington accretion \citep{chenSupereddingtonAccretionBlack2026}, as indeed found in {\softwarestyle Colibre} \citep{ChaikinSuperEddingtonBHAccretion2026} and in a protocluster environment \citep{huskoProtocluster2025}.

In Fig.~\ref{fig:Profile}a, we show the fraction of the enclosed mass in baryons, obtained by averaging over the BCG progenitors
in each halo mass bin. During Stage I, the baryon fraction is about $0.5$ within a
radius of $r \approx 0.05 R_{\rm halo}$, close to the spatial extent of the
stellar distribution, $2 R_{50,\star}$, verifying that the condition of
self-gravitation is satisfied and supporting the interpretation that the
extended star formation may be a result of sub-cloud formation in the SGC.

A direct consequence arising from the scattered star formation is the hot 
stellar dynamics in Stage I.
This conclusion can be reached by considering the typical spin parameter of 
a halo, $\lambda \approx 0.04$ \citep{bullockUniversalAngularMomentum2001},
which indicates a rotational velocity of $V_{\rm c} \sim \lambda V_{\rm halo}$ 
for the gas initially accreted into the halo.
Assuming a significant fraction of specific angular momentum is retained as the gas 
cools, the SGC becomes rotationally supported only when it collapses 
to a radius of $r \sim \lambda R_{\rm halo}$ \citep[see e.g.][]{moFormationGalacticDiscs1998}.
The scattered formation of stars over $R_{50,\star} \gtrsim \lambda R_{\rm halo}$ 
during Stage I thus indicates that sub-clouds fragmented from the SGC
are converted into star clusters at large radii, before they 
can sink inward and rotational support can dominate.
Star clusters therefore inherit the random orbits of sub-clouds and are born 
dynamically hot. Such a `born-hot' scenario provides a possible
physical interpretation for the dominance of intrinsic hotness in early stages, 
as found in \S\ref{ssec:dynamical_heating}.

Due to the shallow potential well of the halo at low $M_{\rm halo}$,
the subsequent feedback from the scattered star formation expels the gas from the 
galaxy and/or prevents the gas from cooling
\citep[e.g.][]{DekelSilk1986,PontzenHowSupernovaFeedback2012,el-badryBreathingFIREHow2016,
kongCoolerPhasesCircumgalactic2026,yuStellarFeedbackDrives2026},
making the gas unable to pile up in the centre of the galaxy to form stars.
Such a negative effect of stellar feedback on star formation 
can be seen from the ratio between $M_\star$ and $M_{\rm halo}$ at $z \gtrsim 6$
(Fig.~\ref{fig:Three_stages_evolution}a; see also \citealt{ChaikinsmfsfrCOLIBRE2026}), 
which is comparable to the typical value of dwarf galaxies at $z=0$ 
\citep{yangEvolutionGalaxyDarkMatter2012,wechslerConnectionGalaxiesTheir2018}.
The effectiveness of the feedback is also
implied by the bursty growth of the representative galaxy 
(Fig.~\ref{fig:Image_evolution}a), in which sudden jumps of $M_\star$ 
are indicators of episodes of intense star formation.
The fluctuations in $R_{50,\star}$ (Fig.~\ref{fig:Image_evolution}c) and $\epsilon_{\rm median,\star}$
(Fig.~\ref{fig:Image_evolution}d), the irregular and elongated morphology,
and the offset of the stellar distribution
relative to the halo centre (Fig.~\ref{fig:Image}c), all indicate
the presence of depletion-replenishment cycles
and the unsettled dynamical state of the galaxy
\citep[see also][]{el-badryBreathingFIREHow2016,TrayfordStarFormationRateStellar2019,wangElevationSuppressionStar2019,
wangGasphaseMetallicityDiagnostic2021,
hopkinsWhatCausesFormation2023}.
These features are consistent with previous studies finding that stellar feedback is
already in place to regulate star formation at $z\gtrsim 6$ 
\citep{chenMassiveDarkMatter2023,wangJWSTMIRIReveals2025,ChaikinsmfsfrCOLIBRE2026}
and to produce gas outflows at these redshifts \citep{lyuFirstStatisticalDetection2026}.

Stage II is characterized by the extremely compact stellar distribution relative 
to that of dark matter, as indicated by the small ratio, 
$R_{50,\star}/R_{\rm halo}$ (Fig.~\ref{fig:Three_stages_evolution}),
and the high stellar density implied by that ratio:
at $z = 4$, the BCGs have assembled stellar masses of $M_\star \approx 10^{10.5}\Msun$
(Fig.~\ref{fig:Three_stages_evolution}a), 
comparable to that of the Milky Way;
their physical sizes, however, are only $R_{50,\star} \lesssim 1\pKpc$ 
(Fig.~\ref{fig:Three_stages_evolution}b);
this implies stellar surface densities of 
$\Sigma_\star \approx M_\star / (2\pi R_{50,\star}^2) \gtrsim 5\times 10^3 \Msunperpcsq$, 
a value typical for GCs and NSCs
found in the local Universe \citep{harrisCatalogParametersGlobular1996,
chenTwophaseModelGalaxy2025,neumayerNuclearStarClusters2020}.
The concentration of star formation in Stage II
can be attributed to the deepening of the potential well of the halo.
As proposed by \citet{bowerDarkNemesisGalaxy2017}, at a critical 
mass of $M_{\rm halo} \sim 10^{12}\Msun(1+z)^{-3/8}$, the potential well 
of the halo is deep enough to maintain a hot gaseous corona surrounding the 
galaxy that prevents the gas heated by stellar feedback from buoyantly 
escaping from the galaxy. 
Consequently, the gas is able to accumulate in the centre of the galaxy, 
where it reaches a high density and forms stars in a compact 
configuration.

A by-product expected from the reduced 
buoyancy of supernova-driven outflows, as shown by
\citet{bowerDarkNemesisGalaxy2017},
is a phase of rapid growth of the central SMBH, which we find to be the case in
our sample as well: 
as seen from Fig.~\ref{fig:Image_evolution}a,
the black hole in the representative galaxy grows rapidly during Stage II.
Such a phase of rapid SMBH growth has also been reported
in other simulations (e.g. `Phase-2' defined by \citealt{liPhysicalProcessesCoevolution2025};
see also \citealt{habouzitSupermassiveBlackHoles2021} for comparison across simulations).
Such rapid black hole growth could lead to an outburst of
AGN feedback, which reduces the neutral gas content 
(Fig.~\ref{fig:Three_stages_evolution}a), lowers the star formation rate (SFR) 
in the inner region of the galaxy (Fig.~\ref{fig:Profile}b),
suppresses further growth of the black hole, and drives the transition from
Stage II to Stage III.
The existence and timing of such a rapid growth phase may be generic only of cosmological
hydrodynamical simulations that adopt Bondi--Hoyle-like black hole accretion,
for which the accretion rate scales with the square of the black hole mass.
The exact halo mass at which such a growth occurs, and the epoch at which
star formation is effectively regulated by AGN feedback, further depend on
the numerical resolution and subgrid models, such as those for BH seeding and
stellar feedback. As shown in Appendix~\ref{app:test_convergence}, changing
the resolution alters the epoch of effective regulation, and switching on the
jet mode delays this epoch.

The compaction of the galaxy also has important implications for its stellar 
dynamics. As the SGC contracts further, the collision rate between sub-clouds
and the drag force exerted by the surrounding gas on them are elevated, 
causing the random motion of the sub-clouds to be efficiently dissipated.
Such a global dissipation of the SGC allows the rotational support
to be established, and turns the cloud into a self-gravitating disc.
This phase of cooler dynamics is indeed seen in the increase of
$\epsilon_{\rm median,\star}$, the decrease of $f_{\rm sph,\star}$ 
(Fig.~\ref{fig:Three_stages_evolution}c, d),
and the presence of a disc-like morphology in the example galaxy
(Fig.~\ref{fig:Image}b, e).
At the minimum of $R_{50,\star}/R_{\rm halo}$ (reached at $z \approx 4$), 
the progenitors of BCGs have $\epsilon_{\rm median,\star} \approx 0.6$ and
$f_{\rm sph,\star} \approx 0.2$.
The radial profile of $\epsilon_{\rm median,\star}$ in Fig.~\ref{fig:Profile}(c) 
further shows that $\epsilon_{\rm median,\star} \approx 0.6$ 
is achieved across a large radial range in BCG progenitors during Stage II, 
indicating the dominance of thick discs over their entire stellar bodies.

Stage III is characterized by the re-expansion of the stellar distribution.
In contrast to the previous stages, {\extword in situ} star formation
in the inner regions of the
BCGs is quenched, as seen from the radial distribution of sSFR 
in Fig.~\ref{fig:Profile}d, and stellar mass growth is dominated by the dry 
channel of accreting {\extword ex situ} stars formed in merging satellites
(see Fig.~\ref{fig:Three_stages_evolution}a
and Fig.~\ref{fig:Morphology_type_different_component}a;
see also \citealt{Rod2017StellarMassAssembly2016,ClauwensThreePhasesGalaxy2018,
TacchellaMorphologyStarFormation2019,DavisonEAGLEViewExSitu2020}).
The suppression of the inner star formation can be attributed to the lack of cold gas,
as seen from the evolution of $M_{\rm HI+H_2}$ of the BCGs shown in
Fig.~\ref{fig:Three_stages_evolution}a.
In fact, most of the gas within the 
halo is in the hot, ionized phase and is thus unavailable for star formation.
The accretion of {\extword ex situ} stars is accompanied by an elongation of the 
stellar distribution (Fig.~\ref{fig:Image}a, d),
which is expected to be aligned with preferential directions of 
satellite orbits and thus the major axis of the host halo 
\citep{BailingInternalExternalAlignment2005,yangAlignmentDistributionSatellites2006}. 
Such an elongated morphology is also seen in many BCGs in other numerical 
simulations \citep[e.g.][]{LiOriginPropertiesMassive2018}, lending support to our results.
Another consequence of the dry assembly is the dynamical heating that
destroys the dynamically cold component, as already explained in 
\S\ref{ssec:dynamical_heating}.

In the BCG outskirts, however, {\extword in situ} star formation continues to occur
during Stage III, at a rate of $\sim 10$--$100\msunperyr$ and an sSFR comparable to that of local
green-valley galaxies (Fig.~\ref{fig:Profile}b, d).
The reason for the formation of the star-forming clouds at large 
radii is unclear, but may be related to the perturbation of halo gas  
by a passing satellite, or to the cooling-induced condensation of halo 
gas enriched by metals that escaped through the fountains of BCGs and 
gas stripped from satellites. 
Extended stellar distributions are thus built both {\extword in situ}
and {\extword ex situ} at large radii, before rotational support can
be established, and once again lead to hot dynamics in the BCGs,
as seen from the hot dynamics measured by $\epsilon_{\rm median,\star}$
and $f_{\rm sph,\star}$ (Fig.~\ref{fig:Morphology_type_different_component}c, d).

The role of gas dissipation in the assembly of BCGs can thus be understood
as follows. 
On the one hand, the radial extent where dissipation of gas takes place 
determines the size of the stellar system formed from the gas.
On the other hand, the spatial locality of dissipation determines whether 
local star formation in sub-clouds proceeds prior to the global mixing of 
gas elements, and thus determines whether random motion can be carried 
away so that rotational motion remains and dominates.
The physical processes underlying the extent and locality of gas dissipation,
however, vary across the stages. In Stage I, the SGC is globally
self-gravitating and gas-rich, so dissipation extends over the whole system:
the formation of sub-clouds within the SGC triggers the scattered star
formation, while stellar feedback prevents the gas from concentrating further.
In Stage III, instead, feedback from accreting SMBHs, which emerges at later
epochs, dominates the depletion of gas from the inner ISM and removes the
global condition of self-gravitation. Dissipation and star formation are then
restricted to distributed islands, such as satellites and star-forming clouds
at large radii. 

We note, however, that the above consistency between 
the simulation and the expectation from analytical estimations remains 
evident and qualitative, rather than conclusive and quantitative; in fact, 
numerical resolution and subgrid models may become important limitations
in resolving dissipation in highly turbulent gas, the accompanying formation
of dense sub-clouds, and star formation and feedback in the sub-clouds. 
We thus regard the role of gas dissipation in the assembly of BCGs as an 
open question, and discuss the potential solutions to this question
in \S\ref{ssec:discussion}.


\section{Summary and discussion}
\label{sec:summary-and-discussion}

\subsection[Summary]{Summary}
\label{ssec:summary}

In this paper, we use the {\simname L200m6} simulation of the {\softwarestyle Colibre} 
project to investigate the formation and evolution of BCGs and the physical processes underlying
the assembly. Our sample includes 42 central galaxies with 
$M_{\rm \star, 50\pKpc} >5\times10^{11}\Msun$ ($M_{\rm halo} \gtrsim 7\times10^{13}\Msun$) 
at $z = 0$, representing the massive end of galaxy populations in the local Universe. 
Our main results and conclusions are summarized as follows.
\begin{enumerate}
\item The pattern of the assembly history of BCGs exhibits three stages, each featuring
a distinct distribution of stars that is shaped by a different origin:
Stage I ($z\gtrsim 6$) is characterized by an extended stellar distribution
($R_{\rm 50,\star}/R_{\rm halo} \gtrsim 0.02$) established by scattered 
star formation; Stage II ($2\lesssim z \lesssim 6$) is characterized by a 
compact stellar distribution 
($R_{\rm 50,\star}/R_{\rm halo} \lesssim 0.02$)
built by concentrated star formation; and Stage III ($z\lesssim 2$) is
characterized again by an extended stellar distribution 
($R_{\rm 50,\star}/R_{\rm halo} \gtrsim 0.02$) but now dominated 
by dry assembly through accretion of {\extword ex situ} stars.
The BCGs typically have hot stellar dynamics ($\epsilon_{\rm median,\star} \lesssim 0.7$)
throughout their assembly history. They are coldest during Stage II,
when thick discs dominate.
Other properties of BCGs also vary systematically across the stages
(\S\ref{ssec:three-stage-evolution}; Figs.~\ref{fig:Image}, \ref{fig:Image_evolution} and
\ref{fig:Three_stages_evolution}).
These results are qualitatively consistent across different resolutions and
AGN feedback models (Appendix~\ref{app:test_convergence}).

\item We quantify when, where and how stars assembled into a BCG progenitor 
at a given $z$. As expected, {\extword ex situ} stars dominate the mass budget of
BCGs only during Stage III.
An interesting finding is that {\extword in situ} star formation of BCGs at low $z$,
albeit less efficient than the accretion of {\extword ex situ} stars, continues to
build the extended, dynamically hot stellar component in the outskirts of BCGs
(\S\ref{ssec:disection}; Figs.~\ref{fig:Morphology_type_different_component} and
\ref{fig:Forming_hot_or_not_new}).

\item Dynamical heating, which has conventionally been regarded as the main cause of morphological transformation of galaxies, is the dominant source of dynamical hotness only during the end of Stage II and Stage III. 
Intrinsic hotness acquired by stars at birth is the dominant source of dynamical 
hotness during Stages I and II for {\extword in situ} stars, as the timescale of star
formation is much shorter than that of dynamical heating at these early epochs.
In particular, the effects of dynamical heating on {\extword in situ} stars
are minimal during Stage II due to the shielding of internal and external 
perturbations by the dense, concentrated stellar distribution. 
The limited effects of dynamical heating during Stages I and II
also hold for {\extword ex situ} stars due to their high intrinsic hotness
(\S\ref{ssec:dynamical_heating}; Figs.~\ref{fig:DYNAMIC_HEATING_degree}
and \ref{fig:DYNAMIC_HEATING_physics}).

\item The origin of the three-stage assembly history is an interplay of
multiple processes.
Among them, stellar feedback limits the concentration of gas in 
Stage I, and AGN feedback emerges later and quenches the inner star formation in 
Stage III; the spatial extent and locality of gas dissipation play a key role 
in determining the size and dynamics of the stellar system.
Some of the processes can be missing in galaxies with lower masses, making BCGs 
a unique laboratory of galaxy formation in which the full set of physical processes 
prevails at certain epochs (\S\ref{ssec:dissipation}; Fig.~\ref{fig:Profile}).

\end{enumerate}

\subsection[Discussion]{Discussion}
\label{ssec:discussion}

The numerical resolution and the subgrid model both deserve scrutiny. We have
performed convergence tests with the simulations that share the same initial
conditions but differ in resolution and AGN feedback model
(Appendix~\ref{app:test_convergence}), and the three-stage evolution is found
to be qualitatively robust. However, as discussed in \S\ref{ssec:dissipation},
the formation of dense sub-clouds and its consequences for global and local
dissipation in the SGC may be important to the spatial distribution and 
dynamics of the stars formed out of the sub-clouds. 
Higher resolutions and finer subgrid models may thus be required for these 
sub-clouds to be properly resolved, and quantitative details of the
three stages of BCG assembly in the simulation used in this paper
may still be affected by the limited 
resolution and subgrid models.

These limitations are likely to be most severe in Stage I: 
the sub-clouds, with typical masses of $\sim10^7\Msun$ and 
densities of $n_{\rm H}\sim10^{3.5}\,\rm cm^{-3}$
\citep{moTwophaseModelGalaxy2024,chenTwophaseModelGalaxy2025,dekelEfficientFormationMassive2023}, are
represented by only a few gas particles in {\simname L200m6}, and even in
{\simname L100m5} by only $\sim10^2$ particles, leaving their internal
structures unresolved. Star formation in such sub-clouds is not missed, as
{\softwarestyle Colibre} adopts a fixed star formation efficiency per
free-fall time with no upper density cutoff \citep{NobelsSubgridModels2024},
and stellar particles do form at the high densities of 
individual sub-clouds (see the birth-time gas density distribution 
of stars in fig.~10 of \citealt{SchayeCOLIBRE2026}). 
However, the coupling of the
stellar feedback with the unresolved gas, such as the pre-supernova feedback
released upon the sampling of a stellar particle
\citep{BenitezLlambayCOLIBRE2026}, may be inadequately
resolved, leaving the star formation efficiency of individual sub-clouds, and
hence the masses and structures of the resulting stellar clumps, uncertain. As
a result, the high densities of the sub-clouds expected in the analytical
model may not be reached in {\softwarestyle Colibre}, and the collisions
between the sub-clouds and the drag force exerted by the surrounding gas on
them can therefore hardly be fully resolved. 

Stage II is affected
by the resolution: our convergence tests
(Appendix~\ref{app:test_convergence}) show that the galaxies tend
to have smaller sizes in the runs with higher resolutions, and that the sizes
of the compact galaxies are comparable to the gravitational softening length
(Figs.~\ref{fig:Image_evolution}c and \ref{fig:Three_stages_evolution}b).
Since gravity is softened below this scale, the compaction stalls once the
galaxy contracts to the softening length, preventing it from becoming more
compact, consistent with \citet{ChaikinProgenitorsJWST2026}, who show that the
progenitors of the $z\gtrsim10$ galaxies in {\softwarestyle Colibre} are
softening-limited. 
The configuration of
the BCGs in {\softwarestyle Colibre}, starting with a sub-pkpc size at
$z \approx 10$ and maintained throughout $z \gtrsim 3$
(Fig.~\ref{fig:Image_evolution}c), may thus be a consequence of the limited
resolution: owing to this softening-induced stagnation, the compaction in
{\softwarestyle Colibre} may not be able to proceed
in the violent, transient manner of the `wet compaction' events that form
`blue nuggets', as found in the {\softwarestyle Vela} simulations
\citep{zolotovCompactionQuenchingHighz2015,lapinerWetCompactionBlue2023}, whose mass resolution ($m_{\rm star}\sim10^{3}\Msun$ and
$m_{\rm dm}=8.3\times10^{4}\Msun$) is higher than that of
{\simname L100m5}.

A further concern lies in the gas from which these stars formed: a sub-cloud
represented by a few gas particles cannot fragment into a hierarchy of denser
clouds, and each gas particle is converted into a single stellar particle that
represents one massive stellar cluster, so that at most a few clusters can
emerge from each sub-cloud. If such a hierarchical 
fragmentation is suppressed, the collisions
between the sub-clouds and the drag force exerted by the surrounding gas
dissipate the random motion of the SGC globally, contracting it into a compact,
rotation-supported disc if sufficient angular momentum is preserved, and into a
dispersion-dominated system otherwise. This sensitivity is illustrated by
existing simulations: in {\softwarestyle TNG50}, whose resolution is
relatively poor, the compaction yields rotation-supported nuclear discs and
bars \citep{luoUbiquitousNuclearDisks2026}, whereas in the higher-resolution
{\softwarestyle Fire-2} simulations, it tends to form dynamically hot bulges
\citep{MaTwoPhaseFormationGalaxies2026}. However, this difference may partly
reflect the subgrid prescriptions, e.g. the absence of AGN feedback in the
latter; nevertheless, the resolution tests presented in
Appendix~\ref{app:test_convergence} show that our conclusions are robust
across two orders of magnitude in mass resolution.

For Stage III, the star-forming clumps in the outskirts of the BCGs raise a
different concern: star formation in such low-density environments is sensitive
to the numerical resolution, and whether the weakly bound clumps are identified
as part of the galaxy or of the intra-cluster light depends on the unbinding
procedure of the structure-finding algorithm, which is known to differ between
{\softwarestyle SUBFIND}-like and {\softwarestyle HBT+}-like finders
\citep{HanHBT2020,ForouharMorenoSubhalofinder2025}. High-resolution zoom-in
simulations of individual BCGs are required for a definitive conclusion.

Our results also carry several implications for observations. The scattered,
clumpy star formation of Stage I matches the clumpy morphology commonly
observed in high-redshift galaxies, suggesting that this early formation mode
can be probed directly by deep imaging surveys. The compact,
rotation-dominated galaxies formed in Stage II resemble the dynamically cold
discs revealed by ALMA observations
\citep[e.g.][]{Rizzostronglenhighzdisk2020,LelliMassiveStellarBulge2021,NeelemanALMAhighzdisk2020,rowlandREBELS25DiscoveryDynamically2024};
the subsequent transition from outside-in to inside-out growth at $z\approx2$
\citep{jiaSizeGrowthShort2024,songTransitionOutsideinInsideOut2026} and the
bending of the size-mass relation of star-forming galaxies at
$M_\star\approx10^{10}\Msun$ at $z\gtrsim2$
\citep[e.g.][]{chenBendingSizeMass2026} may be linked to the compaction and
quenching of the BCG progenitors. As for Stage III, such an elongated
morphology of BCGs is also seen in many observed BCGs (e.g. fig.~19 of \citealt{klugeStructureBrightestCluster2020} and \citealt{euclidCollaborationEuclidQuickData2026}). The expected
counterpart of the scattered star formation is the extended, low-level star
formation in the outskirts of BCGs, which is
difficult to detect owing to its low efficiency; stacking a large number of
BCGs or their progenitors to boost the signal-to-noise ratio provides a
promising probe, a method that has proven effective in detecting weak signals
\citep{limGasContentsGalaxy2018,lanCircumgalacticMediumEBOSS2018,popessoXrayInvisibleUniverse2024,zhangHotCircumgalacticMedium2024,atekEuclidEarlyRelease2024}.

\section*{Acknowledgements}
This work is supported by Double First-Class Discipline Construction-Astronomy 
Discipline at Nanjing University, the National Natural Science Foundation of China 
(Grant no. 12503014), and the Fundamental Research Funds for the Central 
Universities (Grant no. KG202502).
Qinglin Ma thanks Victor Forouhar Moreno, Robert J. McGibbon, Annalisa Pillepich, Thorsten Naab, Volker Springel,
and Dylan Nelson for helpful discussions. Yangyao Chen thanks Enci Wang and Kai
Wang for practical suggestions.
ABL acknowledges support by the Italian Ministry for Universities (MUR)
programme `Dipartimenti di Eccellenza 2023--2027' within the Centro Bicocca di
Cosmologia Quantitativa (BiCoQ), and support by UNIMIB's Fondo Di Ateneo Quota
Competitiva (project 2024-ATEQC-0050).
EC acknowledges support from STFC consolidated grant ST/X001075/1.
FH acknowledges funding from the Netherlands Organization for Scientific
Research (NWO) through research programme Athena 184.034.002.
The computations and presentations in this paper are supported by various 
software: {\softwarestyle Scipy} 
\citep{virtanenSciPy10Fundamental2020}, {\softwarestyle Numpy} 
\citep{VanDerWaltNumPyArrayStructure2011}, {\softwarestyle Matplotlib} 
\citep{hunterMatplotlib2DGraphics2007}, {\softwarestyle Ipython} 
\citep{perezIPythonSystemInteractive2007} and {\softwarestyle Astropy} 
\citep{robitailleAstropyCommunityPython2013,
astropycollaborationAstropyProjectBuilding2018,
astropycollaborationAstropyProjectSustaining2022}.
This work used the DiRAC Data Centric system at Durham University, 
operated by the Institute for Computational Cosmology on behalf of the 
STFC DiRAC HPC Facility (\url{https://www.dirac.ac.uk}).

\section*{Data Availability}

The data points shown in the figures are available from the corresponding author upon reasonable request. 
A public version of the {\softwarestyle Swift} simulation code \citep{SchallerSWIFT2024} 
is available at  \url{http://www.swiftsim.com}. 
The {\softwarestyle Colibre}-specific modules implemented within 
{\softwarestyle Swift} will be released at a later stage alongside the public simulation data.

\bibliographystyle{mnras}
\bibliography{ref.bib}

\appendix

\section{Definitions of galaxy boundary}
\label{app:boundary}

\begin{figure}
    \includegraphics[width=\columnwidth]{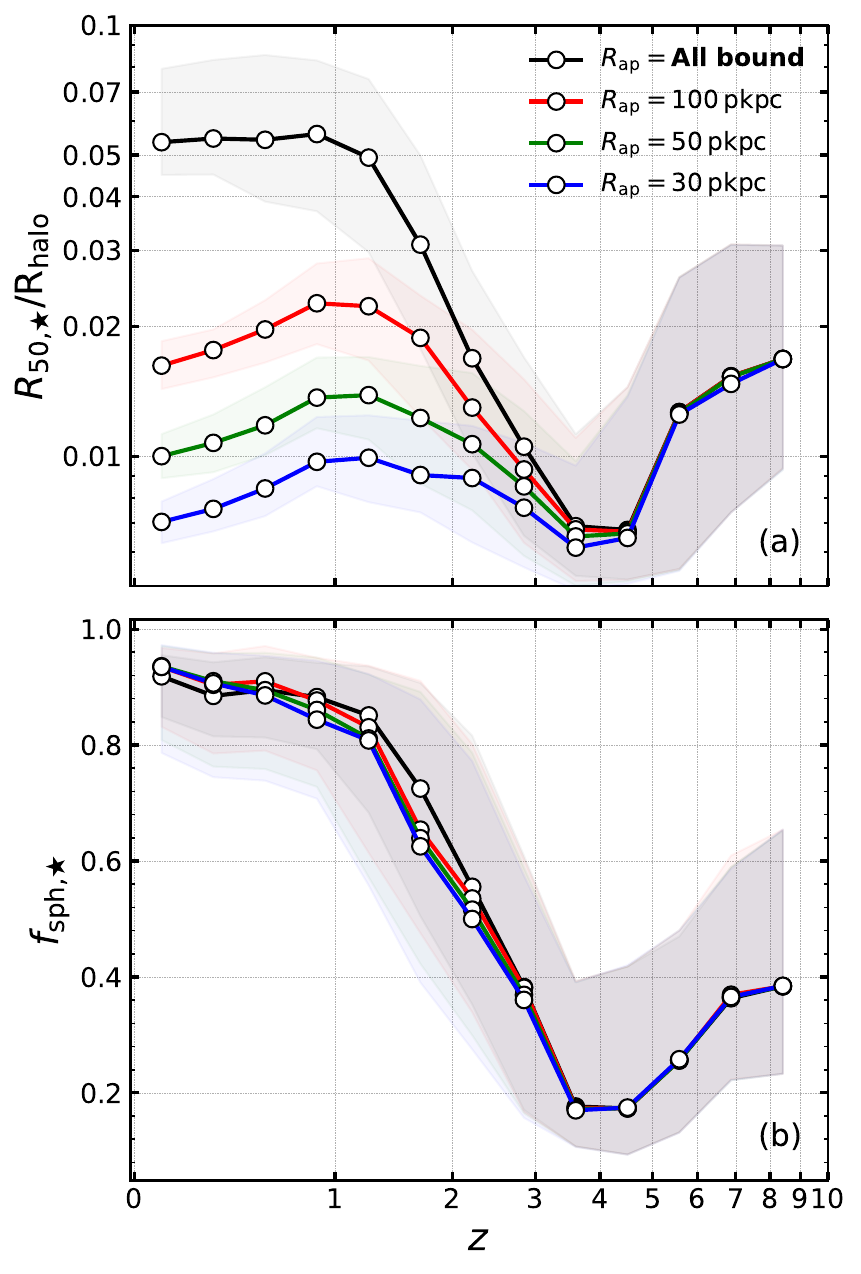}
    \caption{{\figem Evolution of BCG properties for different definitions 
    of galaxy boundaries.}
    Here we show {\figem (a)}, the stellar-to-halo size ratio 
    ($R_{\rm 50,\star}/R_{\rm halo}$),
    and {\figem (b)}, the spheroid-to-total stellar mass ratio 
    ($f_{\rm sph,\star}$),
    both as functions of $z$ along the main progenitor branches of BCGs.
    This figure is similar to Fig.~\ref{fig:Three_stages_evolution}(b)
    and (c), but here we compare the results for different definitions of galaxy boundaries (apertures with radii $R_{\rm ap}$).
    The black curve (labeled $R_{\rm ap}=$ all bound) is obtained using
    the default definition in the main text, in which all bound stars enter 
    the calculation of $R_{50,\star}$, and $f_{\rm sph,\star}$ is measured
    within $2R_{50,\star}$.
    See Appendix~\ref{app:boundary} for details.
    }
    \label{fig:Three_stages_evolution_diffapertures}
\end{figure}

\begin{figure*} \centering
    \includegraphics[width=0.95\textwidth]{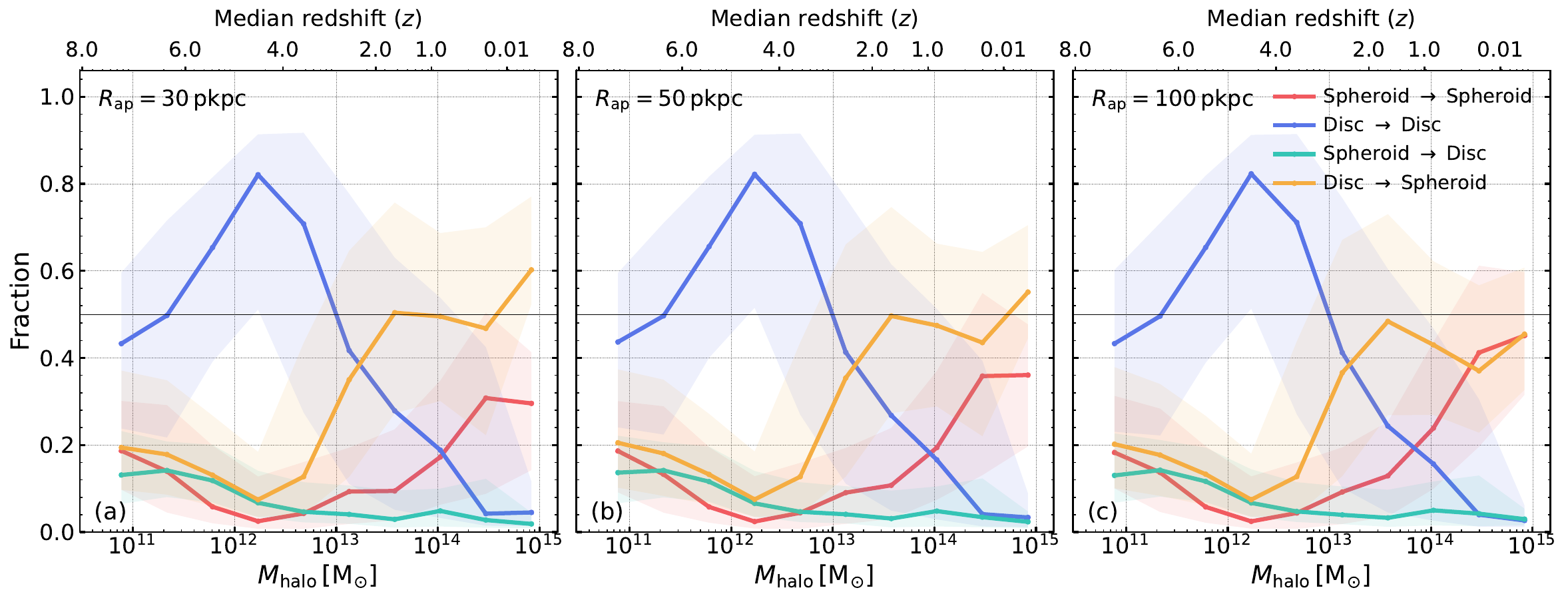}
    \caption{{\figem Fractions of stellar mass with {\extword in situ} origin in the four pathways of
    kinematic transformation for different definitions of galaxy boundaries.}
    This figure is similar to Fig.~\ref{fig:Forming_hot_or_not_new}, 
    but each panel adopts a different definition of the galaxy 
    boundary, as labeled by the aperture radius, $R_{\rm ap}$. 
    See Appendix~\ref{app:boundary} for details.
    }
    \label{fig:Forming_hot_or_not_different_aperture}
\end{figure*}

Extended stellar envelopes have been found in the outskirts of massive galaxies,
which can contain significant fractions of stellar mass in these galaxies
\citep[e.g.][]{mowlaMassdependentSlopeGalaxy2019,klugeStructureBrightestCluster2020,huangOuterStellarMass2022}.
Since our results suggest that stars of different origin tend to be assembled at different radii 
of a BCG (see \S\ref{ssec:disection} and \S\ref{ssec:dissipation}),
the global properties of the BCG, such as stellar mass ($M_\star$) 
and its components, stellar half-mass radius ($R_{50,\star}$), 
formation redshift ($z_{\rm f,median,\star}$), and stellar dynamical metrics 
($f_{\rm sph,\star}$ and $\epsilon_{\rm median,\star}$),
all depend on the definition of the galaxy boundary within which 
the particles are considered to evaluate the properties.
Here we examine how the quantitative results presented in this paper change
with the definition of the galaxy boundary, and whether or not the qualitative 
conclusions hold under different definitions.

To define alternative boundaries for a galaxy, we adapt the set of stellar particles 
used to compute the half-mass radius. In the main text, we include all stars 
gravitationally bound to the galaxy, use them to compute the half-mass radius
($R_{50,\star}$), and evaluate the global properties of the galaxy 
within $2R_{50,\star}$. Here we limit the set of bound stellar particles 
to those within a fixed physical aperture, $R_{\rm ap} = 30$, $50$, or $100\pKpc$, 
from the galactic centre, use them to compute the new half-mass
radius, $R_{50,\star}^{(< R_{\rm ap})}$, and evaluate 
the global properties of the galaxy within $2 R_{50,\star}^{(< R_{\rm ap})}$.

In Fig.~\ref{fig:Three_stages_evolution_diffapertures}, we compare the 
stellar-to-halo size ratio ($R_{50,\star}/R_{\rm halo}$) and the spheroid-to-total 
stellar mass ratio ($f_{\rm sph,\star}$) obtained using different 
definitions, as functions of $z$ along the main progenitor branches of the BCGs.
At $z \gtrsim 3$ ($M_{\rm halo} \lesssim 10^{13}\Msun$, $M_\star \lesssim 10^{11}\Msun$; see Fig.~\ref{fig:Three_stages_evolution}a), the different apertures yield 
almost identical results for $R_{50,\star}/R_{\rm halo}$, a consequence of 
the compact stellar distribution ($R_{\rm 50,\star} \sim 1\pKpc$) 
at these epochs. At $z \lesssim 3$, the {\extword in situ} star formation at small
radii starts to be quenched (Fig.~\ref{fig:Profile}d) 
and {\extword ex situ} growth starts to drive significant size expansion (Fig.~\ref{fig:Three_stages_evolution}b), leading to the divergent evolution of
$R_{50,\star}/R_{\rm halo}$ obtained using different apertures.
Interestingly, the value of $f_{\rm sph,\star}$ remains nearly unchanged
with different apertures at $z \lesssim 3$, likely due to the mergers 
that `heat' the dynamics of both {\extword in situ} and {\extword ex situ} stars
\citep[see also Appendix C of][]{LudlowsizeCOLIBRE2026}.
Unless we limit the aperture to $R_{\rm ap} \lesssim 30\pKpc$, the V-shaped
pattern in the evolution of $R_{50,\star}/R_{\rm halo}$ and $f_{\rm sph,\star}$ 
remains clear, indicating that the division of BCG assembly into three 
stages is robust for the tested apertures.
As shown by \citet{SchayeCOLIBRE2026} and \citet{LudlowsizeCOLIBRE2026},
the definition with $R_{\rm ap} = 50\pKpc$ yields sizes of massive
galaxies consistent with the observational data used in their comparisons. Our results thus 
imply that the real extents of the stellar systems of BCGs can be much
larger (about $5\times$ larger if using all bound particles), and
deeper observations should be able to see these extended stellar haloes.

In Fig.~\ref{fig:Forming_hot_or_not_different_aperture}, we present the fractions 
of {\extword in situ} stellar mass in different pathways of kinematic transformation,
using different definitions of galaxy boundaries.
Compared with those obtained using our default definition in the main text (see Fig.~\ref{fig:Forming_hot_or_not_new}), the fractions show nearly no change
in Stages I and II ($z \gtrsim 2$), consistent with the small change in
galaxy size at these redshifts (Fig.~\ref{fig:Three_stages_evolution_diffapertures}).
In Stage III, the pathway `disc $\rightarrow$ spheroid' 
(`spheroid $\rightarrow$ spheroid') shows a noticeable 
increase (decrease) when using smaller apertures, consistent with the fact 
that the stellar discs formed in Stage II that are later transformed hot 
are predominantly located at small radii, and that {\extword in situ} stars
continuing to form with hot dynamics in low-$z$ BCGs are predominantly 
located in the outskirts (see \S\ref{ssec:dissipation} and 
Fig.~\ref{fig:Profile}). Our results here show that the precise relative importance of dynamical heating and intrinsic hotness does
depend on the choice of aperture, while the conclusion that dynamical heating 
does not drive the kinematic transformation during Stages I and II remains 
robust against the change of aperture.

\section{Dependence of the three-stage assembly on numerical 
resolution and AGN feedback model}
\label{app:test_convergence}

\begin{figure*} \centering
    \includegraphics[width=0.95\textwidth]{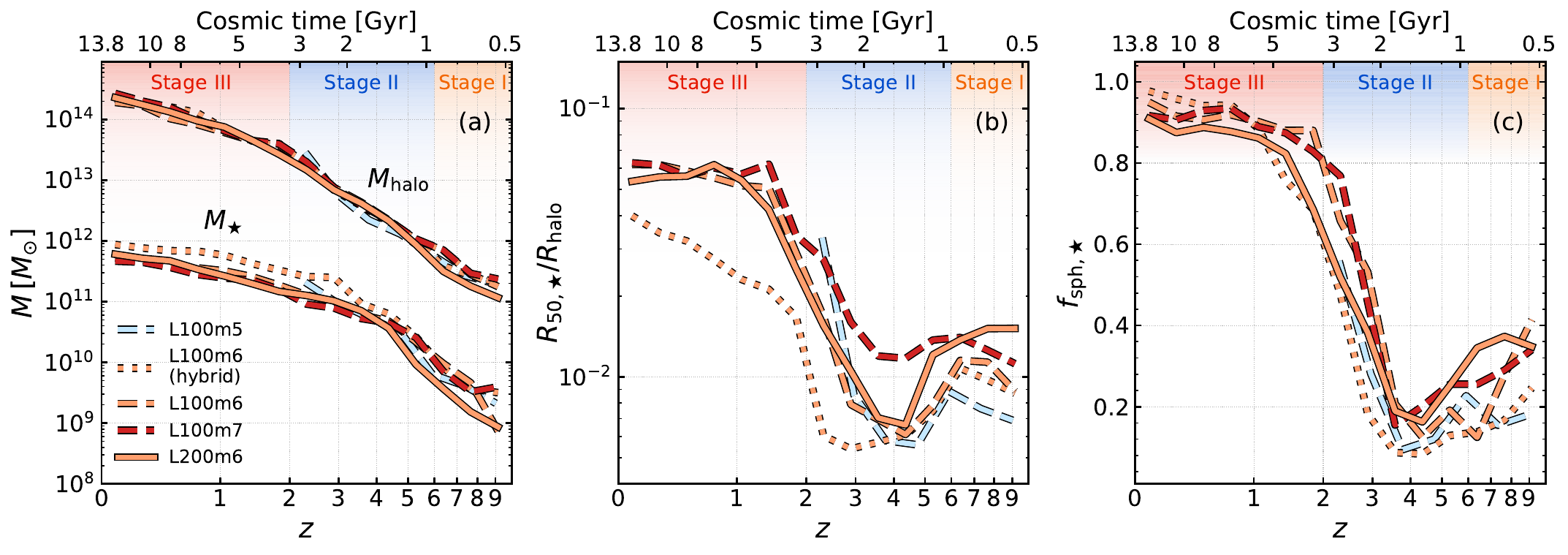}
    \caption{
    {\figem Evolution of BCG properties in simulations with different
    resolutions and AGN feedback models.}
    Here we show {\figem (a)}, halo mass ($M_{\rm halo}$) and stellar mass ($M_\star$),
    {\figem (b)}, stellar-to-halo size ratio ($R_{50,\star}/R_{\rm halo}$),
    and {\figem (c)}, spheroid-to-total stellar mass ratio ($f_{\rm sph,\star}$),
    all as functions of $z$.
    In each panel, the blue, orange, and red dashed curves show the median
    evolution of the eight matched galaxies in {\simname L100m5},
    {\simname L100m6} and {\simname L100m7}, respectively, the orange dotted
    curve shows that in the hybrid-AGN variant of {\simname L100m6}, and the
    orange solid curve shows that of our main sample in {\simname L200m6}.
    See Appendix~\ref{app:test_convergence} for details.}
    \label{fig:Compare_different_resolution}
\end{figure*}

Here we examine whether the three-stage evolution of BCGs described in 
the main text depends on the numerical resolution and on the modelling of AGN feedback.
For this purpose, we use the simulations of the {\softwarestyle Colibre} suite
that share the same initial conditions in a periodic box of $100\,{\rm cMpc}$
on a side. The runs are named after their dark-matter and baryonic particle masses,
$\sim10^5$, $10^6$, and $10^7\Msun$ for {\simname L100m5}, {\simname L100m6}
and {\simname L100m7}, respectively. In addition, we use
a variant of {\simname L100m6} in which the fiducial thermal AGN feedback is
replaced by the hybrid thermal/kinetic jet model of
\citet{huskoHybridActiveGalactic2026}.
Note that {\simname L100m5}, the run with the highest resolution,
is still running and, at the time of writing, has progressed
down to $z\sim2$. It thus covers only Stages I and II.

A fair comparison requires matching the same galaxies across the
simulations. Since the $100\,{\rm cMpc}$ runs share the same initial
conditions, we design the following matching algorithm:
\begin{enumerate}
    \item We select the galaxies with $M_{\star, 50\pKpc} > 5\times10^{11}\Msun$, 
    the same threshold used to select the sample of BCGs in the main text
    (see \S\ref{ssec:sample}), 
    at $z=0$ in
    {\simname L100m6}, yielding eight galaxies in total.
    \item For each galaxy, we collect the IDs of the dark matter particles within the virial radius of the main progenitor at $z=6$. This redshift is chosen because the progenitor halo
    already contains a large number ($\sim10^6$) of dark matter particles by then,
    which ensures a robust match while keeping the computational cost low.
    \item We trace these particles back to the initial-condition snapshot, where
    their positions define the Lagrangian region of the halo.
    \item In the initial conditions of the target simulation, we use a KD-tree to
    find the dark matter particles nearest to these positions, and record their IDs
    as the matched particles.
    \item We trace the matched particles forward to $z=6$ in the target simulation,
    and select the halo that contains the largest number of them as the
    corresponding `same' halo in that simulation.
    \item We repeat the procedure in the reverse direction to confirm that the
    matching is mutually consistent.
\end{enumerate}

Using this method, we match the eight galaxies in {\simname L100m6} to their
counterparts in {\simname L100m5}, {\simname L100m7} and the hybrid-AGN variant
of {\simname L100m6}. We obtain $M_{\rm halo}$,
$M_\star$, $R_{50,\star}$ and $f_{\rm sph,\star}$ with the same definitions as those in
\S\ref{ssec:properties};
Fig.~\ref{fig:Compare_different_resolution} compares
the evolution of these properties among the different simulations, with the
median evolution of our main sample in {\simname L200m6} shown for reference.

Over the redshift range available for each simulation, the matched galaxies
exhibit qualitatively consistent evolution. Quantitatively, however, systematic
differences are present.
The galaxies tend to have smaller sizes and dynamically colder
discs in the runs with higher resolutions. 
In {\simname L100m7}, the run with the lowest resolution,
the compaction in Stage II appears to be weaker, likely because the
gravitational softening length is too large to allow the gas to contract into
a compact configuration (see \S\ref{sec:summary-and-discussion}).

In the hybrid-AGN variant
of {\simname L100m6}, the AGN feedback becomes effective at a later time,
prolonging the compaction and resulting in more stars and thus a larger
$M_\star$. Interestingly, this does not lead to a longer duration of the
dynamically cold state: $f_{\rm sph,\star}$ instead increases rapidly at
$z=2$--$3$, suggesting that the jets have an additional impact on the stellar
morphology beyond the suppression of star formation. In Stage III, the hybrid
model reduces the sizes of the galaxies to some extent
(Fig.~\ref{fig:Compare_different_resolution}b), an outcome likely related to 
the suppression of star formation in the BCG outskirts by the jets.

Finally, the runs that extend to $z=0$ yield similar present-day stellar masses
for the matched galaxies. During Stage I, the progenitors in the $100\,{\rm cMpc}$
suite assemble significantly more stellar mass than those in {\simname L200m6}. Since {\simname L200m6}
does not share the same initial conditions as those in the 
$100\,{\rm cMpc}$ runs, this difference is likely caused by cosmic 
variance.

Two caveats of this comparison should be mentioned. 
First, we cannot expect identical results across the simulations owing to 
stochastic effects \citep{BorrowImpactStochasticModelling2023}. 
Part of the quantitative differences between the runs may thus be
caused by such stochastic effects, and robust statistical comparisons may
require a sample larger than the eight matched galaxies.
Second, in a hydrodynamical simulation, increasing the resolution both
improves the numerical sampling and changes the galaxy-formation
model, for example by moving the initial zone of influence of subgrid feedback
to smaller spatial and mass scales. This can in turn modify the
effects of feedback on larger scales, beyond the $z=0$ stellar masses and 
sizes of intermediate-mass galaxies used in the recalibration of the 
subgrid model.

\bsp	
\label{lastpage}
\end{document}